\pdfoutput=1
\documentclass[letterpaper,twocolumn,10pt]{article}
\PassOptionsToPackage{hyphens}{url} %
\usepackage{usenix2019_v3}
\usepackage{amsmath}
\usepackage{graphicx}
\usepackage{enumitem}
\usepackage{xspace}
\usepackage{tcolorbox}
\usepackage{pifont}
\tcbuselibrary{breakable}
\usepackage{algpseudocode}
\algrenewcommand\algorithmicindent{1.0em}
\makeatletter
\newcounter{algorithm}
\def\fps@algorithm{tbp}
\def\ftype@algorithm{4}
\def\ext@algorithm{loa}
\def\fnum@algorithm{Algorithm~\thealgorithm}
\newenvironment{algorithm}[1][tbp]{\@float{algorithm}[#1]}{\end@float}
\newcommand{\algtitle}[1]{\refstepcounter{algorithm}\hrule height 0.8pt\kern2pt\noindent{\bfseries Algorithm~\thealgorithm}\ #1\par\kern2pt\hrule\kern2pt}
\makeatother
\definecolor{algcomment}{HTML}{008080}
\newcommand{\algcmt}[1]{{\color{algcomment}\itshape //~#1}}
\definecolor{findaccent}{RGB}{158,90,16}
\definecolor{findframe}{RGB}{214,170,110}
\definecolor{findfill}{RGB}{253,247,236}
\newcounter{finding}
\newtcolorbox{findingbox}{breakable,fontupper=\fontsize{9.5}{11.5}\selectfont,colback=findfill,colframe=findframe,boxrule=0.5pt,arc=1.5pt,left=4pt,right=4pt,top=3pt,bottom=3pt,boxsep=0pt,before skip=7pt plus 2pt minus 1pt,after skip=7pt plus 2pt minus 1pt}
\newenvironment{finding}{\refstepcounter{finding}\begin{findingbox}\noindent\textbf{\textcolor{findaccent}{Finding~\thefinding.}}\hspace{0.33em}\ignorespaces}{\looseness=-1\end{findingbox}}
\newcommand{\fkey}[1]{\textbf{\textcolor{findaccent}{#1}}}
\newcommand{\sys}{\textsc{Refit}\xspace}
\newcommand{\hw}[1]{\textsf{#1}}
\microtypecontext{spacing=nonfrench}
\hypersetup{pdfauthor={},pdftitle={Refit: Model- and Workload-Driven Reconfiguration of Cross-Vendor Clusters for Cost-Efficient LLM Serving}}

\newcommand{\ffc}[1]{\textcolor{black}{#1}}

\newcommand{\rev}[1]{\textcolor{black}{#1}}%
\newcommand{\tighteq}{\setlength{\abovedisplayskip}{5pt}\setlength{\belowdisplayskip}{5pt}}%
\newcommand{\ceq}[1]{\mbox{\small$\displaystyle #1$}}%
\begin{document}
\date{}
\title{Refit: Model- and Workload-Driven \textcolor{black}{Reconfiguration} of Cross-Vendor Clusters for Cost-Efficient LLM Serving}
\author{
{\rm Youhe Jiang$^{\dagger}$\footnotemark[1]\hspace{0.8em}Ziming Mao$^{\ddagger}$\footnotemark[1]\hspace{0.8em}Jiayi Nie$^{\dagger}$\footnotemark[1]\hspace{0.8em}Zeyu Cao$^{\dagger}$\hspace{0.8em}Taiyi Wang$^{\S}$\hspace{0.8em}Haoran Wu$^{\dagger}$}\\
{\rm Hanzhang Shen$^{\P}$\hspace{0.8em}Rika Antonova$^{\dagger}$\hspace{0.8em}Robert Mullins$^{\dagger}$\hspace{0.8em}Yi Xu$^{\clubsuit}$\hspace{0.8em}Binhang Yuan$^{\heartsuit}$\hspace{0.8em}Fangcheng Fu$^{\spadesuit}$}\\
{\rm Aakanksha Chowdhery$^{\diamond}$\hspace{0.8em}Adnan Aziz$^{\clubsuit}$\hspace{0.8em}Ion Stoica$^{\ddagger}$\hspace{0.8em}Eiko Yoneki$^{\dagger}$}\\[0.3em]
$^{\dagger}$University of Cambridge\hspace{0.8em}$^{\ddagger}$UC Berkeley\hspace{0.8em}$^{\S}$Reflection AI\hspace{0.8em}$^{\P}$University of Illinois Urbana-Champaign\\
$^{\clubsuit}$Meta\hspace{0.8em}$^{\heartsuit}$HKUST\hspace{0.8em}$^{\spadesuit}$Shanghai Jiao Tong University\hspace{0.8em}$^{\diamond}$Stanford University
}
\maketitle
\begingroup\renewcommand\thefootnote{\fnsymbol{footnote}}\footnotetext[1]{Equal contribution.}\endgroup
\thispagestyle{plain}

\begin{abstract}
Large language model (LLM) serving increasingly runs on cross-vendor clusters.
Existing work focuses on optimizing the model deployment on these clusters to maximize LLM serving performance.
However, existing clusters are rarely \textcolor{black}{configured} for the model and workload they serve, which makes it hard to maximize serving cost-efficiency even with an optimized model deployment.
There are two investment paths to \textcolor{black}{reconfigure} an existing cross-vendor cluster: (\textbf{\underline{i}}) adding or removing accelerator chips and (\textbf{\underline{ii}}) upgrading or downgrading the interconnect links connecting existing accelerator chips.
We characterize both paths on cross-vendor clusters, demonstrating how the benefit of each path varies across models and workloads and how the two paths interact.
This motivates model- and workload-driven \textbf{\textcolor{black}{reconfiguration}} of existing cross-vendor clusters, jointly adjusting accelerator chips and interconnect links to maximize serving cost-efficiency, and informs the \textcolor{black}{configuration} of future cross-vendor clusters.
We therefore introduce \sys, a cluster \textcolor{black}{reconfiguration} framework that takes a target model, its workload, an existing cross-vendor cluster, \rev{and an investment budget}, and returns the \textcolor{black}{reconfiguration} that maximizes serving cost-efficiency.
\sys prices both investment paths in one currency with a cost model, simulates each candidate \textcolor{black}{reconfiguration}, and selects the \textcolor{black}{reconfiguration} and its model deployment with a two-level scheduling algorithm.
Across two models and three workloads on two cross-vendor clusters of NVIDIA and AMD GPUs, \sys improves serving cost-efficiency by 45\% on average (up to 70\%) over the optimized model deployment on the existing cross-vendor cluster, by 12\% on average (up to 38\%) over adjusting accelerator chips alone, and by 34\% on average (up to 64\%) \mbox{over adjusting interconnect links alone.}
\end{abstract}

\section{Introduction}
\label{sec:intro}

\ffc{Large language models (LLMs) have become increasingly important. To accommodate the ever-increasing demands of LLM applications like coding agents and personal agents~\cite{aubakirova2026stateofai,zhu2026tracelab,meta2026muse}, }
\textcolor{black}{current clusters often hold the accelerator chips of several vendors and generations, as LLM providers nowadays buy from more than one vendor~\cite{anthropic2025tpu,openai2026codexspark}.
For example, Meta deploys AMD Instinct GPUs for inference alongside the hardware of other partners and its in-house MTIA accelerator chips~\cite{meta2026amd}.
Each vendor also releases a new generation of accelerator chips about every year while older generations stay in service for years~\cite{nvidia2026rubin,amd2024roadmap,google2026gpus}.
On such clusters, serving one model across the accelerator chips of different vendors has already become a practical choice in research prototypes and production deployments~\cite{wang2026demystifyinghetero,moreh2026crossvendor,cisco2026mlperf}.
For example, Cisco serves GPT-OSS 120B in an MLPerf Inference submission with the prefill phase on eight NVIDIA H200 GPUs and the decode phase on eight AMD MI350X GPUs~\cite{cisco2026mlperf}.}

\ffc{However, the cluster configuration seldom changes with the served model or workload.
Specifically, new LLMs are released in rapid succession. 
\textcolor{black}{For example, organizations in the United States and China alone released 94 notable AI models in 2025, close to two per week~\cite{aiindex2026}.}
Each model release also enables new workload patterns, calling for different cluster capabilities~\cite{griggs2024melange,jiang2025demystifying}.
In contrast, the accelerator chips and interconnect links in the cluster are often bought before the model and workload that they end up serving exist~\cite{wang2026demystifyinghetero}.
As a result, a cluster is rarely \textcolor{black}{configured} for the model \mbox{and workload that it serves~\cite{wang2026demystifyinghetero,griggs2024melange}.}}

\textcolor{black}{The mismatch between a cluster and the model and workload that it serves leaves substantial room for improving serving cost-efficiency~\cite{griggs2024melange,jiang2025demystifying}.
Cross-vendor clusters widen this mismatch, as the accelerator chips of different vendors and generations differ in how well they suit the current model and workload~\cite{choquette2023h100,smith2024mi300}.}
This paper therefore aims at model- and workload-driven \textbf{\textcolor{black}{reconfiguration}} of existing cross-vendor clusters, and at informing how future cross-vendor clusters should be \textcolor{black}{configured}.
The core problem becomes: \textit{given a target model, its workload, and an existing cross-vendor cluster, how should the cluster be \mbox{\textcolor{black}{reconfigured} to maximize serving cost-efficiency?}}

\begin{figure}[t]
\centering
\includegraphics[width=\columnwidth]{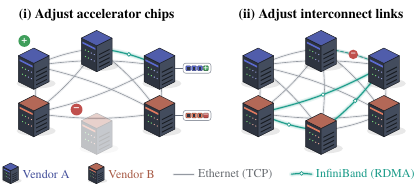}
\caption{The two investment paths to \textcolor{black}{reconfigure} an existing cross-vendor cluster. Each accelerator machine is colored by its vendor, and every pair of accelerator machines is linked. (\textbf{\underline{i}}) Adjusting the accelerator chips adds ($+$) or removes ($-$) whole machines, or individual accelerator chips within a machine. (\textbf{\underline{ii}}) Adjusting the interconnect links replaces the TCP-class Ethernet interconnect links between the machines with RDMA interconnect links such as InfiniBand, or the reverse.}
\label{fig:paths}
\end{figure}

\textcolor{black}{Two types of configurable resources in a cluster affect the serving performance most}: the accelerator \textit{chips} and the interconnect \textit{links} between them.
A \textcolor{black}{reconfiguration} of an existing cross-vendor cluster can act on either of them, which gives two investment paths (Figure~\ref{fig:paths}):
\begin{itemize}[leftmargin=*,topsep=0.25em,itemsep=0.25em,parsep=0pt,partopsep=0pt]
\item The \textbf{first investment path} adjusts the accelerator chips, adding or removing\footnote{\rev{The existing cluster is one of the pools that production platforms keep for each model and workload class~\cite{jaiswal2025sageserve,xiang2025aegaeon,anthropic2025postmortem,openai2026codexspark}. The accelerator chips that a \textcolor{black}{reconfiguration} removes therefore return to the other pools of the platform and no longer count toward the cost of the \textcolor{black}{reconfigured} cluster.}} accelerator chips of each vendor to match the demands of the target model and workload.
For example, a compute-bound prefill phase favors accelerator chips that offer higher compute throughput, whereas a memory-bandwidth-bound decode phase favors accelerator chips that offer higher memory bandwidth~\cite{patel2024splitwise,zhong2024distserve}.
\item The \textbf{second investment path} adjusts the interconnect links, installing faster physical connections between the existing accelerator machines\footnote{An \emph{accelerator machine} is a server that holds several accelerator chips of one vendor. Different accelerator machines in a cluster hold accelerator chips of the same vendor or of different vendors.} to enable joint serving across them or downgrading the physical connections that are rarely used.
For example, an RDMA interconnect link (e.g., InfiniBand) between accelerator machines permits \textcolor{black}{prefill-decode (PD)} disaggregated serving across them~\cite{wang2026demystifyinghetero,chen2025multivendor,park2026hawk}, whereas a TCP-class Ethernet interconnect link confines each phase within a single accelerator machine\textcolor{black}{~\cite{liu2024cachegen,nvidia2025nixl,zhong2024distserve}}.
\end{itemize}
These paths can deliver substantially different improvements in serving cost-efficiency: (\textbf{\underline{i}}) adding accelerator chips expands the cluster's capacity at the cost of new accelerators, whereas (\textbf{\underline{ii}}) upgrading interconnect links exploits the cluster's existing capacity at the cost of new network hardware.

\textcolor{black}{Determining how to invest is essential, as an inappropriate investment raises the cost of the cluster while providing little or no improvement in its serving performance.
Our characterization (\S\ref{sec:char}) demonstrates this as follows.
First, adding accelerator chips does not always help, as accelerator chips added to the prefill phase and to the decode phase return different gains on different models and workloads, and adding them to the wrong phase lowers the serving cost-efficiency by up to 34\% (\textbf{Findings~\ref{find:phases} to~\ref{find:cluster}}).
Second, upgrading the interconnect links does not always help, as the upgrade only adds cost when the interconnect links are not the bottleneck or the model deployment\footnote{\emph{Model deployment} specifies how a model runs on a given cluster, including the resource allocation and the parallelism strategy of each \textcolor{black}{replica}.} does not use them, which lowers the serving cost-efficiency by up to 11\% (\textbf{Findings~\ref{find:links} and~\ref{find:deploy}}).
Third, each investment can change the return of the other investment, as an interconnect link upgrade that raises the serving cost-efficiency by 3\% on its own can reduce the 28\% improvement of added accelerator chips to 22\% (\textbf{Finding~\ref{find:path}}).
Finally, an investment helps only under the investment budget (\S\ref{sec:formulation}) it is chosen for, as different investment budgets correspond to distinct investment choices (\textbf{Finding~\ref{find:budget}}).
Determining a good \textcolor{black}{reconfiguration} is therefore \textit{non-trivial} and \rev{\textit{hard to plan manually}}, as \rev{the return of each investment depends on the target model and workload, the model deployment, the other investment, and the investment budget, which all interact with one another}.}\looseness=-1

\begin{table}[t]
\caption{\rev{Comparison of \sys with representative existing work on LLM serving cluster optimization.} \rev{Cluster \textcolor{black}{reconfiguration} denotes changing the accelerator chips and interconnect links of an existing cluster under the investment budgets.}}
\label{tab:related}
\centering
\footnotesize
\setlength{\tabcolsep}{3pt}
\begin{tabular*}{\linewidth}{l@{\hspace{\tabcolsep}\extracolsep{\fill}}|c|c|c|c|c}
\hline
 & \textbf{Model} & \textbf{Chip} & \textbf{Link} & \textbf{Cross-} & \textbf{Cluster} \\
\textbf{Existing work} & \textbf{deployment} & \textbf{selection} & \textbf{selection} & \textbf{vendor} & \textbf{\textcolor{black}{reconfig.}} \\ \hline
HexGen~\cite{jiang2023hexgen} & \ding{51} & \ding{55} & \ding{55} & \ding{55} & \ding{55} \\ \hline
DistServe~\cite{zhong2024distserve} & \ding{51} & \ding{55} & \ding{55} & \ding{55} & \ding{55} \\ \hline
Chen et al.~\cite{chen2025multivendor} & \ding{51} & \ding{55} & \ding{55} & \ding{51} & \ding{55} \\ \hline
M\'elange~\cite{griggs2024melange} & \ding{55} & \ding{51} & \ding{55} & \ding{55} & \ding{55} \\ \hline
Jiang et al.~\cite{jiang2025demystifying} & \ding{51} & \ding{51} & \ding{55} & \ding{55} & \ding{55} \\ \hline
Choi et al.~\cite{choi2026topologies} & \ding{51} & \ding{55} & \ding{51} & \ding{55} & \ding{55} \\ \hline
\sys (ours) & \ding{51} & \ding{51} & \ding{51} & \ding{51} & \ding{51} \\ \hline
\end{tabular*}
\end{table}

\textcolor{black}{Unfortunately, this problem is challenging and unexplored.}
Existing work on serving cluster optimization \rev{addresses the model deployment on a given cluster~\cite{jiang2023hexgen,zhong2024distserve}, the model deployment across the accelerator chips of different vendors~\cite{chen2025multivendor}, the cost-efficient mix of GPU types for a given model and workload~\cite{griggs2024melange,jiang2025demystifying}, or the cost-effectiveness of network topologies~\cite{choi2026topologies} (Table~\ref{tab:related})}.
None of these works tackles the \textcolor{black}{reconfiguration} problem of existing cross-vendor clusters.
This paper instead treats the accelerator chips and the interconnect links of an existing cross-vendor cluster as joint investments, and selects these investments by the serving cost-efficiency they yield for the target model and workload.

We introduce \sys, a cluster \textcolor{black}{reconfiguration} framework that takes a target model, its workload, an existing cross-vendor cluster, \rev{and an investment budget}, and returns the \textcolor{black}{reconfiguration} that maximizes serving cost-efficiency.
Applied to an empty cluster, \sys also informs the \textcolor{black}{configuration} of future cross-vendor clusters.
\mbox{Our contributions are summarized as follows:}

\vspace{0.25em}
\noindent\textbf{\underline{Contribution 1:}} \rev{We present a detailed characterization of the two investment paths on a cross-vendor cluster of NVIDIA and AMD GPUs (\S\ref{sec:char}). We demonstrate in seven findings that the accelerator chips, the interconnect links, and the model deployment each change serving cost-efficiency and interact with one another. These findings call for a joint \textcolor{black}{reconfiguration} of the cluster and its model deployment \rev{for the target model and workload} under the investment budget.}

\vspace{0.25em}
\noindent\textbf{\underline{Contribution 2:}} We formulate the \textcolor{black}{reconfiguration} of an existing cross-vendor cluster as a serving cost-efficiency maximization over \textcolor{black}{feasible investment plans}. We design \sys to solve this optimization problem and implement it end to end, with \rev{(\textbf{\underline{i}})} a cost model that prices \textcolor{black}{a feasible investment plan}, \rev{(\textbf{\underline{ii}})} a simulator that estimates the serving performance of each candidate cluster \textcolor{black}{reconfiguration}, and \rev{(\textbf{\underline{iii}})} a \rev{two-level} scheduling algorithm that selects the \textcolor{black}{reconfiguration} and its model deployment (\S\ref{sec:design}, \S\ref{sec:impl}).\looseness=-1

\vspace{0.25em}
\noindent\textbf{\underline{Contribution 3:}} We evaluate \sys on \rev{two} models and \rev{three} workloads over \rev{two existing cross-vendor clusters} (\S\ref{sec:eval}). The \textcolor{black}{reconfigurations} that \sys selects improve serving cost-efficiency \rev{by 45\% on average (up to 70\%) over the optimized model deployment on the existing cluster, by 12\% on average (up to 38\%)} over adjusting accelerator chips alone\rev{,} and \rev{by 34\% on average (up to 64\%)} over adjusting interconnect links alone\rev{. From these results, we analyze for which models, workloads, and budgets each path is the better investment, and how future cross-vendor clusters should be \textcolor{black}{configured}.}\looseness=-1

\section{Background}
\label{sec:background}

\noindent\textbf{LLM serving.}
An LLM serving system answers each request in two phases.
Prefill processes the whole prompt in one pass and is bound by the compute throughput of the accelerator chip~\cite{pope2023efficiently,patel2024splitwise}.
Decode produces one token per step and, at every step, reads the model weights and the \textcolor{black}{key-value (KV) cache} of all earlier tokens from memory, so it is bound by memory bandwidth, while memory capacity bounds how many requests can be served at once~\cite{pope2023efficiently,zhong2024distserve}.
This paper measures a cluster by its \emph{serving cost-efficiency}: the serving throughput it sustains for the target model and workload while meeting the latency requirements of the workload, divided by the cost of its accelerator chips and interconnect links.

\vspace{0.25em}
\noindent\textbf{PD disaggregation.}
The two phases of LLM serving demand different resources, the prefill phase being compute-bound and the decode phase memory-bandwidth-bound, and colocating them on the same accelerator chips causes interference between them~\cite{zhong2024distserve,patel2024splitwise}.
PD disaggregation therefore runs prefill and decode on separate accelerator chips~\cite{zhong2024distserve,patel2024splitwise,qin2025mooncake}.
The cost of the split is the KV-cache transfer of each prompt from the prefill instance\footnote{An \emph{instance} is a serving engine that runs one replica of the target model on one or more accelerator chips of the cluster.} to the decode instance, which reaches gigabytes for a long prompt~\cite{zhong2024distserve}: over RDMA interconnect links such as InfiniBand it adds little to the time to first token (TTFT)~\cite{patel2024splitwise,zhong2024distserve}, whereas over TCP-class Ethernet interconnect links the data passes through host memory and the transfer can dominate TTFT~\cite{wang2026demystifyinghetero}.
Whether PD disaggregation pays off across accelerator machines thus \mbox{depends on the interconnect links between them.}

\vspace{0.25em}
\noindent\textbf{Parallelism.}
A model too large for one accelerator chip is served by several accelerator chips under a parallelism strategy\rev{~\cite{shoeybi2019megatron,narayanan2021megatron,aminabadi2022deepspeed,meta2026musespark,choquette2023h100}}.
Tensor parallelism (TP) splits every layer across the accelerator chips and merges their partial results with a collective at every layer~\cite{shoeybi2019megatron,narayanan2021megatron}.
Pipeline parallelism (PP) gives each accelerator chip a contiguous block of layers and forwards only activations between blocks~\cite{narayanan2021megatron,pope2023efficiently}.
Data parallelism (DP) replicates the model and divides the requests among the replicas~\cite{aminabadi2022deepspeed,zhong2024distserve}.
Expert parallelism (EP) spreads the experts of a mixture-of-experts layer over several accelerator chips and routes each token to the accelerator chips holding its experts~\cite{lepikhin2021gshard,deepseek2024v3}.
These parallelisms form the model deployment, which decides how much throughput the same hardware delivers.
\sys optimizes the model deployment for every candidate cluster \textcolor{black}{reconfiguration}, so that the two investment paths are compared at their best model deployments \rev{for the target model and workload}.\looseness=-1

\vspace{0.25em}
\noindent\textbf{Cross-vendor clusters.}
Accelerator chips are bought in rounds~\cite{wang2026demystifyinghetero}, and each round chooses among the current accelerator chips of several vendors, all of which now deliver a new generation about every year~\cite{nvidia2026rubin,amd2024roadmap}: NVIDIA introduced Blackwell in 2024, Blackwell Ultra in 2025, and Rubin in 2026~\cite{nvidia2024blackwell,nvidia2025blackwellultra,nvidia2026rubin}, AMD introduced MI325X in 2024, MI355X in 2025, and MI455X in 2026~\cite{amd2024roadmap,amd2025mi350,amd2026mi400}, and Google introduced Trillium in 2024 and Ironwood in 2025~\cite{google2024trillium,google2025ironwood}.
A generation then stays in service for far longer than a year: V100 GPUs introduced in 2017 and TPU v4 chips deployed since 2020 are both still offered on Google Cloud~\cite{nvidia2017volta,jouppi2023tpuv4,google2026gpus,google2026tpuv4}, and MI250X GPUs introduced in 2021 still power Frontier, the third-fastest system on the June 2026 TOP500 list~\cite{amd2021mi200,top500jun2026}.
A cluster expanded over several years therefore holds accelerator chips of several generations and vendors.
\textcolor{black}{For example, Anthropic runs Claude on NVIDIA GPUs, Amazon Trainium, and up to one million Google TPUs~\cite{anthropic2025tpu}, and Fireworks serves Llama on AMD MI300 alongside NVIDIA H100~\cite{fireworks2024llama}.}

\vspace{0.25em}
\noindent\textbf{Challenges of cross-vendor serving.}
Serving a model across the accelerator chips of several vendors raises two challenges.
(\textbf{\underline{i}}) The accelerator chips of different vendors differ in compute throughput, memory capacity, memory bandwidth, and price~\cite{choquette2023h100,smith2024mi300,jouppi2023tpuv4}.
For example, an AMD MI300X carries 192\,GB of HBM3 at 5.3\,TB/s, compared with the 80\,GB at 3.35\,TB/s of an NVIDIA H100~\cite{smith2024mi300,choquette2023h100}.
The model deployment must therefore place each instance and each phase on the accelerator chips that suit it.
(\textbf{\underline{ii}}) The software stacks of different vendors are incompatible.
The communication library is NCCL on NVIDIA GPUs and RCCL on AMD GPUs~\cite{nvidia2025nccl,amd2025rccl}.
Existing work typically keeps TP within one vendor and transfers the KV cache across vendors for PD disaggregation~\cite{wang2026demystifyinghetero,chen2025multivendor}.
This transfer is costlier than within one vendor, as the KV cache that one vendor's kernels produce differs in precision format and memory layout from what another vendor's kernels consume~\cite{wei2026hmaserve,chen2025multivendor}.
It is also harder to implement, as the two vendors' communication mechanisms do not interoperate and no vendor library spans them~\cite{park2026hawk,moreh2026crossvendor}.
\textcolor{black}{\sys solves the first challenge by utilizing its scheduling algorithm (\S\ref{sec:sched}), and solves the second challenge by implementing cross-vendor communication with UCCL~\cite{zhou2025uccl} (\S\ref{sec:impl}).}

\vspace{0.25em}
\noindent\textbf{Scheduling across accelerator types and vendors.}
Existing LLM serving systems address the first challenge by scheduling the model deployment among the heterogeneous and cross-vendor resources of a given cluster.
Heterogeneous serving systems spread a model deployment over the GPUs of different types within one vendor, choosing a cost-efficient mix of GPU types~\cite{griggs2024melange,jiang2025demystifying} or placing one model across GPUs of unequal compute and memory capability~\cite{jiang2023hexgen,mei2025helix,yao2026opentela}.
For example, M\'elange selects the mix of GPU types that serves a workload at the lowest cost~\cite{griggs2024melange}, and HexGen partitions one model over GPUs that differ in compute throughput, memory capacity, and interconnect links~\cite{jiang2023hexgen}.
Cross-vendor serving systems extend the model deployment across vendors, prefilling a model on one vendor's accelerator chips and decoding it on another's~\cite{wang2026demystifyinghetero,chen2025multivendor,wei2026hmaserve,moreh2026crossvendor,cisco2026mlperf}.
For example, Moreh serves GPT-OSS 120B with NVIDIA H100 prefill and AMD MI300X decode~\cite{moreh2026crossvendor}, and HMA-Serve pairs GDDR-based Tenstorrent accelerator chips for prefill with HBM-based NVIDIA A100 GPUs for decode~\cite{wei2026hmaserve}.
\textcolor{black}{Wang et al.~\cite{wang2026demystifyinghetero} analyzed the design space of heterogeneous PD disaggregated serving and reported a deployment that prefills GLM5.1 on MetaX C600 and decodes on NVIDIA Hopper.}
These systems optimize the model deployment for a given cluster; this paper instead \textcolor{black}{reconfigures} an existing cross-vendor cluster to improve its serving cost-efficiency.\looseness=-1

\vspace{0.25em}
\noindent\textbf{\rev{Budgets of cluster \textcolor{black}{reconfiguration}.}}
\rev{A \textcolor{black}{reconfiguration} of an existing cluster is bounded by two budgets: (\textbf{\underline{i}}) an investment budget that limits the cost of the accelerator chips and interconnect links that the \textcolor{black}{reconfiguration} adds, and (\textbf{\underline{ii}}) an accelerator chip budget that limits the number of accelerator chips of each type, as the supply of accelerator chips is limited~\cite{wang2026demystifyinghetero}.
Cluster \textcolor{black}{reconfiguration} is therefore a constrained optimization problem, which maximizes the serving cost-efficiency of the \textcolor{black}{reconfigured} cluster for the target model and workload within both budgets.
Existing systems optimize a given cluster~\cite{jiang2023hexgen,mei2025helix,chen2025multivendor} or select a cluster from scratch~\cite{griggs2024melange,jiang2025demystifying}, and thus do not bound the changes that a \textcolor{black}{reconfiguration} makes to an existing cluster. We specifically incorporate both budgets into our problem formulation as constraints on the \textcolor{black}{reconfigured} cluster (\S\ref{sec:formulation}).}\looseness=-1

\begin{figure}[t]
\centering
\includegraphics[width=\columnwidth]{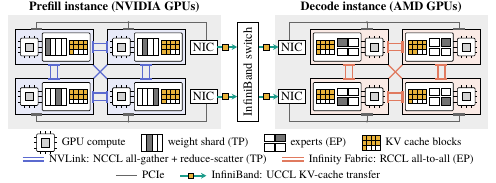}
\caption{Illustrative example of cross-vendor LLM serving. The prefill instance runs on NVIDIA GPUs under TP with NCCL collectives, and the decode instance runs on AMD GPUs under EP with RCCL collectives. The KV cache is transferred over InfiniBand with UCCL.}
\label{fig:xvendor}
\end{figure}

\vspace{0.25em}
\noindent\textbf{Communication across vendors.}
Existing works address the second challenge by building the KV-cache transfer across vendors directly on RDMA, with three techniques.
Transfer engines such as Mooncake's Transfer Engine, NIXL, and UCCL move the KV cache as raw bytes over RDMA between accelerator chips of different vendors~\cite{qin2025mooncake,nvidia2025nixl,zhou2025uccl,cisco2026mlperf}.
\textcolor{black}{For example, UCCL~\cite{zhou2025uccl} provides a vendor-portable RDMA transport that runs on NVIDIA and AMD GPUs and backs KV-cache transfer in NIXL, and Cisco~\cite{cisco2026mlperf} pairs H200 prefill with MI350X decode over NIXL and UCCL in an MLPerf submission.}
HAWK and HMA-Serve convert tensor layouts and precisions where the two vendors differ~\cite{park2026hawk,wei2026hmaserve}.
Chen et al., Moreh, and HMA-Serve stage the transfer through host memory where a direct accelerator-to-accelerator RDMA path is unavailable~\cite{chen2025multivendor,moreh2026crossvendor,wei2026hmaserve}.
\sys utilizes these techniques for efficient communication across vendors rather than contributing a new communication library.
The communication cost that remains is then set by the interconnect links between the accelerator machines, and whether to upgrade or downgrade these interconnect links is one of the two investment decisions that \sys makes for the target model and workload.
Figure~\ref{fig:xvendor} shows an example of cross-vendor LLM serving.

\section{Characterization}
\label{sec:char}
This section characterizes how the two investment paths introduced in \S\ref{sec:intro} change the serving cost-efficiency of an existing cross-vendor cluster for different models and workloads.

\vspace{0.25em}
\begin{table}[t]
\caption{Illustrative examples of the cost of hardware items.
The acquisition cost is the highest reported price of each accelerator chip~\cite{akash2026a100,leswing2024blackwellprice,sabrepc2026mi250} and of each interconnect link, where the RDMA interconnect link counts a network card, a switch port, and a cable~\cite{supermicro2026connectx7,naddod2026sn5600,naddod2026splitter} and the TCP interconnect link counts an Ethernet network card~\cite{intel2026e810ordering}.
The power draw is the power in use that each maker states~\cite{nvidia2026a100page,nvidia2026h100page,amd2026mi250page,nvidia2026connectx7spec,nvidia2026sn5600spec,intel2026e810brief}.
The electricity cost is the cost of this power draw over the service lifetime of three years at \mbox{\$0.15 per kWh} \rev{(\S\ref{sec:cost})}.}
\label{tab:cost}
\centering
\footnotesize
\setlength{\tabcolsep}{5pt}
\begin{tabular}{l|r|r|r|r|r}
\hline
\textbf{Hardware item} & \textbf{A100} & \textbf{H100} & \textbf{MI250} & \textbf{RDMA} & \textbf{TCP} \\ \hline
\textbf{Acquisition (\$)} & 15,000 & 40,000 & 14,364 & 2,501 & 242 \\ \hline
\textbf{Power (W)} & 400 & 700 & 500 & 33.2 & 8.9 \\ \hline
\textbf{Electricity (\$)} & 1,577 & 2,759 & 1,971 & 131 & 35 \\ \hline
\end{tabular}
\end{table}
\noindent\textbf{Characterization setup.}
We serve Qwen3.5-122B-A10B (122B), Llama-3.3-70B (70B), and Qwen3.8-27B (27B)~\cite{qwen2026qwen35,grattafiori2024llama3,qwen2026qwen38} on a cross-vendor cluster of NVIDIA A100 and AMD MI250 GPUs, using four GPUs with TP$=$4 for 122B, two GPUs with TP$=$2 for 70B, and one GPU for 27B.
\rev{The hardware setup of the cluster is detailed in \S\ref{sec:setup}.}
We use two workloads: the multi-turn sessions of coding agents in OpenSWE~\cite{ahmad2026openswetraces}, issued turn by turn in their recorded order, and the story-writing requests of WritingPrompts~\cite{fan2018hierarchical}, which pair a short prompt with a long story.
For each model and workload, we vary the cluster along the two investment paths (Figure~\ref{fig:paths}) and the model deployment between colocated\footnote{A \emph{colocated} model deployment runs prefill and decode on the same accelerator chips, whereas a PD disaggregated model deployment runs the two phases on separate sets of accelerator chips (\S\ref{sec:background}).} and PD disaggregated.
We report the serving cost-efficiency (\S\ref{sec:background}) as the characterization metric, where \rev{Table~\ref{tab:cost} lists} the cost of accelerator chips and interconnect links \rev{(\S\ref{sec:cost})}.

\vspace{0.25em}
\begin{figure}[t]
\centering
\includegraphics[width=\columnwidth]{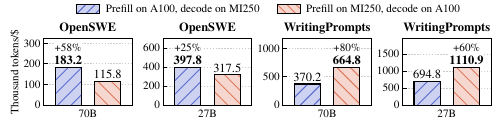}
\caption{Serving cost-efficiency of model deployments (1P1D) with different inference phases on different vendors.}
\label{fig:phase}
\end{figure}
\noindent\textbf{A100 and MI250 GPUs favor different phases on different workloads.}
We serve 70B and 27B on both workloads and compare two PD disaggregated model deployments (1P1D)\footnote{\emph{$x$P$y$D} means $x$ prefill instances and $y$ decode instances.}: (\textbf{\underline{i}}) prefill on the A100 GPUs with decode on the MI250 GPUs and (\textbf{\underline{ii}}) prefill on the MI250 GPUs with decode on the A100 GPUs.
The accelerator chips of the two vendors are connected with RDMA interconnect links.
Figure~\ref{fig:phase} reports the serving cost-efficiency of each model deployment in thousand tokens per dollar of lifetime cost (\S\ref{sec:cost}).
On OpenSWE, the first model deployment achieves 183.2 thousand tokens per dollar for 70B and 397.8 for 27B, which is 58\% and 25\% more than the 115.8 and 317.5 of the second.
On WritingPrompts, the ranking reverses.
The second model deployment achieves 664.8 thousand tokens per dollar for 70B and 1,110.9 for 27B, which is 80\% and 60\% more than the 370.2 and 694.8 of the first.
The A100 GPUs outperform the MI250 GPUs in both phases, with 1.33$\times$ to 1.35$\times$ the effective prefill throughput and 1.52$\times$ to 1.77$\times$ the effective decode throughput.
Each workload thus favors the A100 GPUs for its dominant phase, which is prefill on OpenSWE with its long prompts and decode on WritingPrompts with its long stories.
\textcolor{black}{Table~\ref{tab:phaserank} reports the prefill and decode cost-efficiency of the A100, H200, MI300X, and MI250 GPUs (\S\ref{sec:setup}) for 70B on OpenSWE in thousand tokens per dollar.
In prefill, the A100 and H200 GPUs rank above the MI300X and MI250 GPUs, whereas in decode, the MI300X GPUs rank above the H200 GPUs and the MI250 GPUs rank above the A100 GPUs.}

\begin{table}[t]
\color{black}
\caption{\textcolor{black}{Prefill and decode cost-efficiency of four GPUs for 70B on OpenSWE in K\,tok/\$, with ranks in parentheses.}}
\label{tab:phaserank}
\centering
\footnotesize
\setlength{\tabcolsep}{3.5pt}
\begin{tabular*}{\linewidth}{l@{\hspace{\tabcolsep}\extracolsep{\fill}}|r|r|r|r}
\hline
\textbf{Phase} & \textbf{A100} & \textbf{H200} & \textbf{MI300X} & \textbf{MI250} \\ \hline
Prefill & \textbf{9,045} (1) & 8,757 (2) & 7,552 (3) & 6,135 (4) \\ \hline
Decode & 509 (4) & 728 (2) & \textbf{760} (1) & 559 (3) \\ \hline
\end{tabular*}
\end{table}
\begin{finding}\label{find:phases}
Accelerator chips of different vendors \fkey{favor different phases} on different workloads.
The assignment of the prefill and decode phases to the accelerator chips of each vendor should follow the target workload.
\end{finding}

\vspace{0.25em}
\begin{table}[t]
\caption{Lifetime cost, serving throughput, and serving cost-efficiency of 70B and 27B on OpenSWE when A100 GPUs are added to prefill or MI250 GPUs to decode.}
\label{tab:chips}
\centering
\footnotesize
\setlength{\tabcolsep}{3.5pt}
\begin{tabular*}{\linewidth}{l|l@{\hspace{\tabcolsep}\extracolsep{\fill}}|r|r|r}
\hline
\textbf{Model} & \textbf{Deployment} & \textbf{Cost (K\$)} & \textbf{tok/s} & \textbf{K tok/\$} \\ \hline
70B & Baseline (1P1D) & 71.1 & 137.64 & 183.2 \\ \cline{2-5}
 & + Prefill GPUs (2P1D) & 104.2 & 228.20 & \textbf{207.1} \\ \cline{2-5}
 & + Decode GPUs (1P2D) & 103.8 & 132.73 & 121.0 \\ \hline
27B & Baseline (1P1D) & 38.2 & 160.50 & 397.8 \\ \cline{2-5}
 & + Prefill GPU (2P1D) & 54.8 & 251.36 & \textbf{434.3} \\ \cline{2-5}
 & + Decode GPU (1P2D) & 54.5 & 155.72 & 270.3 \\ \hline
\end{tabular*}
\end{table}

\noindent\textbf{Adding GPUs does not always raise serving cost-efficiency.}
We serve 70B and 27B on OpenSWE and use the model deployments of \textbf{Finding~\ref{find:phases}} as the baseline model deployments, which run prefill on the A100 GPUs and decode on the MI250 GPUs.
We then double the GPUs of one phase: (\textbf{\underline{i}}) the A100 GPUs for prefill (2P1D) and (\textbf{\underline{ii}}) the MI250 GPUs for decode (1P2D) (Table~\ref{tab:chips}).
Either addition raises the lifetime cost of the cluster by 43\% to 47\% across the two models.
The added A100 GPUs raise the serving throughput by 66\% for 70B and 57\% for 27B, which raises the serving cost-efficiency by 13\% and 9\%.
The added MI250 GPUs change the serving throughput by less than 4\%, which lowers the serving cost-efficiency by 34\% and 32\%.
Exchanging the vendors added to each phase leads to the same result, as MI250 GPUs added to prefill (2P1D) raise the serving throughput by 61\% for 70B and 67\% for 27B, whereas A100 GPUs added to decode (1P2D) change the serving throughput by less than 5\% for both models.
Prefill is the limiting phase of both baseline model deployments, so added prefill GPUs relieve it, whereas added decode GPUs wait for prefill and add only cost.
An added accelerator chip thus pays off only when the serving throughput rises by more than the lifetime cost.

\begin{finding}\label{find:chips}
\fkey{More accelerator chips} do not imply more serving cost-efficiency.
Accelerator chips should be added only where they relieve the limiting phase and removed where the workload leaves them underused.
\end{finding}

\vspace{0.25em}
\begin{table}[t]
\caption{Serving cost-efficiency (K tok/\$) of the colocated and the PD disaggregated model deployments of 70B and 27B on OpenSWE on clusters with different accelerator chips.}
\label{tab:cluster}
\centering
\footnotesize
\setlength{\tabcolsep}{5pt}
\begin{tabular*}{\linewidth}{l|l@{\hspace{\tabcolsep}\extracolsep{\fill}}|r|r}
\hline
\textbf{Model} & \textbf{Cluster} & \textbf{Colocated} & \textbf{Disaggregated} \\ \hline
70B & 2 A100 + 2 MI250 & 166.8 & 183.2 (1P1D) \\ \cline{2-4}
 & 4 A100 + 2 MI250 & \textbf{217.7} & 207.1 (2P1D) \\ \cline{2-4}
 & 2 A100 + 4 MI250 & 168.7 & 201.9 (2P1D) \\ \hline
27B & 1 A100 + 1 MI250 & 383.1 & 397.8 (1P1D) \\ \cline{2-4}
 & 2 A100 + 1 MI250 & 419.8 & 434.3 (2P1D) \\ \cline{2-4}
 & 1 A100 + 2 MI250 & 362.2 & \textbf{465.9} (2P1D) \\ \hline
\end{tabular*}
\end{table}

\noindent\textbf{PD disaggregated model deployments do not always achieve the highest serving cost-efficiency.}
We serve 70B and 27B on OpenSWE on the baseline cluster and the two enlarged clusters of Table~\ref{tab:chips} and compare the colocated and the PD disaggregated model deployments (1P1D, 2P1D, or 1P2D) with their highest serving cost-efficiencies (Table~\ref{tab:cluster}).
For 70B, on the baseline cluster (1P1D) and with the added MI250 GPUs (2P1D), the PD disaggregated model deployment achieves 10\% and 20\% more serving cost-efficiency than the colocated model deployment.
The PD disaggregated model deployment keeps prefill on the A100 GPUs as OpenSWE favors (\textbf{Finding~\ref{find:phases}}) and runs the added MI250 GPUs in prefill as well, which relieves the limiting phase (\textbf{Finding~\ref{find:chips}}).
With the added A100 GPUs, the colocated model deployment instead achieves 5\% more serving cost-efficiency than the PD disaggregated model deployment, and reaches the highest serving cost-efficiency among the three clusters.
The added A100 GPUs leave the PD disaggregated model deployment with more prefill capacity than its decode can follow, whereas the colocated model deployment uses the added A100 GPUs for both phases.
For 27B, the PD disaggregated model deployment achieves 3\% to 29\% more serving cost-efficiency on all three clusters, and reaches its highest serving cost-efficiency with the added MI250 GPUs (2P1D).

\begin{finding}\label{find:cluster}
Clusters with different accelerator chips \fkey{favor different model deployments}, and different models favor different clusters and model deployments too.
Accelerator chips should therefore be planned together with the model and model deployment that run on them.
\end{finding}

\vspace{0.25em}
\begin{figure}[t]
\centering
\includegraphics[width=\columnwidth]{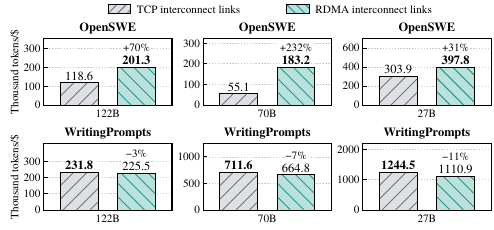}
\caption{Serving cost-efficiency of PD disaggregated model deployments (1P1D) with TCP and RDMA interconnect links.}
\label{fig:links}
\end{figure}
\noindent\textbf{RDMA does not benefit every workload.}
We serve 122B, 70B, and 27B on both workloads with the PD disaggregated model deployments (1P1D) and upgrade the interconnect links between the accelerator machines from TCP to RDMA (Figure~\ref{fig:links}), where 122B runs prefill on the MI250 GPUs and decode on the A100 GPUs for both workloads.
On OpenSWE, the upgrade raises the serving cost-efficiency by 70\% for 122B, 232\% for 70B, and 31\% for 27B.
The long prompts of OpenSWE produce a large KV cache for every request, and its transfer from the prefill instance to the decode instance limits the serving throughput over TCP.
RDMA removes this bottleneck, which raises the serving throughput to 1.8$\times$ for 122B, 3.6$\times$ for 70B, and 1.5$\times$ for 27B.
On WritingPrompts, the upgrade lowers the serving cost-efficiency by 3\% for 122B, 7\% for 70B, and 11\% for 27B.
The short prompts of WritingPrompts leave little KV cache to transfer, so the upgrade raises the serving throughput by less than 1\% for 122B and 70B and 2\% for 27B, which does not offset the lifetime cost that the upgrade adds to the cluster.

\begin{finding}\label{find:links}
\fkey{Faster interconnect links} between the accelerator machines do not imply more serving cost-efficiency.
Interconnect link adjustments should be planned together \mbox{with the target workload that uses them.}
\end{finding}

\vspace{0.25em}
\begin{table}[t]
\caption{Lifetime cost, serving throughput, and serving cost-efficiency of the colocated and the PD disaggregated model deployments of 122B and 70B on OpenSWE with TCP interconnect links and with RDMA interconnect links.}
\label{tab:deploy}
\centering
\footnotesize
\setlength{\tabcolsep}{3.5pt}
\begin{tabular*}{\linewidth}{l|l@{\hspace{\tabcolsep}\extracolsep{\fill}}|r|r|r}
\hline
\textbf{Model} & \textbf{Deployment} & \textbf{Cost (K\$)} & \textbf{tok/s} & \textbf{K tok/\$} \\ \hline
122B & Colocated + TCP & 132.2 & 239.43 & 171.3 \\ \cline{2-5}
 & Colocated + RDMA & 136.9 & 239.43 & 165.4 \\ \cline{2-5}
 & Disaggregated + TCP & 132.2 & 165.77 & 118.6 \\ \cline{2-5}
 & Disaggregated + RDMA & 136.9 & 291.32 & \textbf{201.3} \\ \hline
70B & Colocated + TCP & 66.4 & 125.31 & 178.6 \\ \cline{2-5}
 & Colocated + RDMA & 71.1 & 125.31 & 166.8 \\ \cline{2-5}
 & Disaggregated + TCP & 66.4 & 38.66 & 55.1 \\ \cline{2-5}
 & Disaggregated + RDMA & 71.1 & 137.64 & \textbf{183.2} \\ \hline
\end{tabular*}
\end{table}

\noindent\textbf{RDMA does not benefit every model deployment.}
We serve 122B and 70B on OpenSWE with a colocated model deployment and with a PD disaggregated model deployment (1P1D) and compare TCP interconnect links with RDMA interconnect links for both of them (Table~\ref{tab:deploy}).
The colocated model deployment serves one instance on the accelerator chips of each vendor and never uses the interconnect links, so its serving throughput is the same with TCP and with RDMA.
RDMA therefore only adds cost, which lowers its serving cost-efficiency by 3\% for 122B and 7\% for 70B.
The PD disaggregated model deployment transfers the KV cache over the interconnect links, so RDMA raises its serving throughput to 1.8$\times$ for 122B and 3.6$\times$ for 70B and its serving cost-efficiency to 1.7$\times$ for 122B and 3.3$\times$ for 70B.
Additionally, with RDMA interconnect links, the model deployment with the highest serving cost-efficiency is PD disaggregated, and with TCP interconnect links, the model deployment with the highest serving cost-efficiency is colocated.

\begin{finding}\label{find:deploy}
Different model deployments \fkey{favor different interconnect links}, which in turn change the optimal model deployment.
Interconnect links should be planned together with the model deployment that uses them.
\end{finding}

\vspace{0.25em}
\begin{figure}[t]
\centering
\includegraphics[width=\columnwidth]{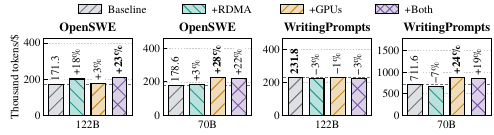}
\caption{Serving cost-efficiency of each cluster with TCP interconnect links, with RDMA interconnect links, with added GPUs, and with both of these investments.}
\label{fig:invest}
\end{figure}
\noindent\textbf{Different models and workloads favor different investments.}
For 122B and 70B on both workloads, we compare three investments on the cluster (1P1D) with TCP interconnect links: (\textbf{\underline{i}}) upgrading the interconnect links to RDMA, (\textbf{\underline{ii}}) adding GPUs (2P1D or 1P2D), and (\textbf{\underline{iii}}) both (Figure~\ref{fig:invest}), using the model deployment with the highest serving cost-efficiency in every case.
For 70B on both workloads and for 122B on OpenSWE, adding GPUs raises the serving cost-efficiency by 3\% to 28\%, whereas for 122B on WritingPrompts, adding GPUs lowers the serving cost-efficiency by 1\% (\textbf{Findings~\ref{find:phases} to~\ref{find:cluster}}).
For 70B on OpenSWE and for 70B and 122B on WritingPrompts, upgrading the interconnect links on top of the added GPUs lowers the serving cost-efficiency, whereas for 122B on OpenSWE, upgrading the interconnect links alone raises the serving cost-efficiency by 18\% (\textbf{Findings~\ref{find:links} and~\ref{find:deploy}}).
For 122B on OpenSWE, combining both investments raises the serving cost-efficiency by 23\% rather than the 18\% and the 3\% that upgrading the interconnect links and adding GPUs achieve alone, because the combined investment enables a model deployment that benefits from PD disaggregation and balances its prefill and decode phases.
Overall, the best investment differs across the four cases of model and workload that we compare, so neither investment path is the best choice for every target model and workload.

\begin{finding}\label{find:path}
\fkey{Neither investment path dominates} across the models and workloads we evaluate, and an investment that is weak alone can pay off in combination.
Investments in accelerator chips and interconnect links should be planned together for each target model and workload.
\end{finding}

\noindent\textbf{\rev{Different investment budgets result in different investment choices.}}
\rev{We use the characterization setup of 70B on OpenSWE in Figure~\ref{fig:invest} as an example.
An investment budget of \$0 (baseline, 1P1D) leaves the existing cluster at 178.6 thousand tokens per dollar.
With a \$10K investment budget, the investment choice is to upgrade the interconnect links, which increases the serving cost-efficiency by 3\%.
With a \$35K investment budget, the investment choice is to add two A100 GPUs, which increases the serving cost-efficiency by 28\%.
More observations are demonstrated in \S\ref{sec:e2e}, where the best investment choice is made by the scheduling algorithm of \sys (\S\ref{sec:sched}) based on the investment budget.}
\begin{finding}\label{find:budget}
\rev{\fkey{Different investment budgets} result in different investment choices for the same target model and workload.}
\rev{Investments should therefore be planned together under the given investment budget of each \textcolor{black}{reconfiguration}.} 
\end{finding}

\section{\texorpdfstring{\sys}{Refit} Design}
\label{sec:design}
Guided by our characterization (\S\ref{sec:char}), this section presents the design of \sys.
The problem formulation casts the \textcolor{black}{reconfiguration} of an existing cross-vendor cluster as a maximization of serving cost-efficiency (\S\ref{sec:formulation}).
The cost model prices each candidate cluster \textcolor{black}{reconfiguration} in one currency (\S\ref{sec:cost}).
The simulator estimates the serving throughput of each candidate cluster \textcolor{black}{reconfiguration} (\S\ref{sec:sim}).
The scheduling algorithm selects the cluster \mbox{\textcolor{black}{reconfiguration} and its model deployment (\S\ref{sec:sched}).}

\subsection{Problem Formulation}
\label{sec:formulation}
\noindent\textbf{Inputs.}
\sys takes four inputs: (\textbf{\underline{i}}) the target model $M$; (\textbf{\underline{ii}}) the workload $W$ with a latency requirement $\tau_W$; (\textbf{\underline{iii}}) the existing cross-vendor cluster $C=(N,L)$ of $G$ accelerator machines\textcolor{black}{, where the set $N=\{n_1,\dots,n_G\}$ gives the accelerator chips, $n_g$ is the number of accelerator chips that accelerator machine $g$ holds, the set $L=\{\ell_1,\dots,\ell_G\}$ gives the interconnect links, $\ell_g\in\mathcal{L}$ is the interconnect link of accelerator machine $g$, and $\mathcal{L}$ is the set of available interconnect link types (e.g., TCP-class Ethernet and RDMA over Converged Ethernet (RoCE))}; and (\textbf{\underline{iv}}) an investment budget $B$ and an accelerator chip budget $b=\{b_1,\dots,b_J\}$ for the $J$ available types of accelerator chips, where $b_j$ is the maximum number of accelerator chips of type $j$ in the \textcolor{black}{reconfigured} cluster.
As in production RoCE datacenters~\cite{guo2016rdma,gangidi2024rdma}, all accelerator machines connect to one switched Ethernet network, so an interconnect link belongs to an accelerator machine rather than to a pair of accelerator machines.
Two accelerator machines communicate over an RDMA interconnect link type only if both of them hold it, and over TCP-class Ethernet otherwise.

\vspace{0.25em}

\begin{figure}[t]
\centering
\includegraphics[width=\columnwidth]{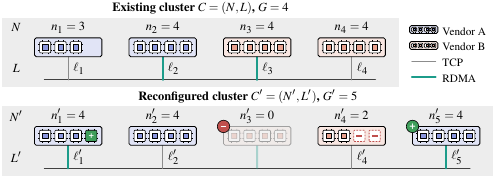}
\caption{Illustrative example of the problem formulation. In the existing cluster $C$ with $G=4$, $n_g$ counts the accelerator chips of accelerator machine $g$ and $\ell_g$ is its interconnect link. In the \textcolor{black}{reconfigured} cluster $C'$ with $G'=5$, accelerator chips are added ($n'_1>n_1$) or removed ($n'_4<n_4$), accelerator machines are removed ($n'_3=0$) or added ($n'_5=4$), and interconnect links are upgraded ($\ell'_1$), downgraded ($\ell'_2$) or kept ($\ell'_4$).}
\label{fig:form}
\end{figure}
\noindent\textbf{Decisions.}
\sys makes two decisions:
\begin{itemize}[leftmargin=*,topsep=0.25em,itemsep=0.25em,parsep=0pt,partopsep=0pt]
\item \textbf{\textcolor{black}{Reconfigured} cluster.} \sys decides the \textcolor{black}{reconfigured} cluster $C'=(N',L')$, where the sets $N'$ and $L'$ correspond to the two investment paths \mbox{(Figure~\ref{fig:paths})}.
$N'=\{n'_1,\dots,n'_{G'}\}$ adjusts the accelerator chips, where $n'_g>n_g$ adds and $n'_g<n_g$ removes accelerator chips within accelerator machine $g$, $n'_g=0$ removes accelerator machine $g$, and every $g>G$ is an added accelerator machine.
$L'=\{\ell'_1,\dots,\ell'_{G'}\}$ adjusts the interconnect links, where $\ell'_g\in\mathcal{L}$ keeps or replaces $\ell_g$ for $g\le G$ and is the interconnect link of an added accelerator machine for $g>G$.
Figure~\ref{fig:form} shows an illustrative example.
\item \textbf{Model deployment.} \sys decides the model deployment $d=(a,r,p)\in\mathcal{D}(C')$ of the target model $M$ on the \textcolor{black}{reconfigured} cluster $C'$, where $a$, $r$ and $p$ are the instance type (prefill, decode, or colocated), the resource allocation and the parallelism strategy of each instance, and $\mathcal{D}(C')$ is the set of valid model deployments that $C'$ can run.\footnote{A model deployment is \emph{valid} if the accelerator chips allocated to every instance have enough memory to hold the target model $M$. The simulator checks this memory feasibility for every model deployment (\S\ref{sec:sim}).}
\end{itemize}

\vspace{0.25em}

\noindent\textbf{Objective.}
Let $T(C',d)$ and $\tau(C',d)$ be the serving throughput and latency that the \textcolor{black}{reconfigured} cluster $C'$ sustains under the model deployment $d$ for the workload $W$.
Let $K(C')$ be the cost of the \textcolor{black}{reconfigured} cluster $C'$, which is the acquisition cost of its accelerator machines,\footnote{An \emph{accelerator machine} has its own acquisition cost and draws its own power apart from its accelerator chips~\cite{peng2023chipletcloud,patel2024power}.} accelerator chips, and interconnect links plus the cost of the electricity that these hardware items draw.
\sys computes the cost $K(C')$ with the cost model (\S\ref{sec:cost}) and estimates the serving throughput and latency $T(C',d)$ and $\tau(C',d)$ with the simulator (\S\ref{sec:sim}).
\sys then selects the \textcolor{black}{reconfigured} cluster $C'$ and the model deployment $d$ that maximize the serving cost-efficiency:
{\tighteq
\begin{equation}
\label{eq:objective}
\ceq{\begin{aligned}
(C'^{*},d^{*})={}&\operatorname{arg\,max}_{C'\in\mathcal{R}(C),\,d\in\mathcal{D}(C')}\ T(C',d)/K(C'),\\
\text{s.t.}\ \ &\tau(C',d)<\tau_W,\ \ I(C')\le B,\ \ \textstyle\sum_{g\in\mathcal{G}_j}n'_g\le b_j,\ \forall j,
\end{aligned}}
\end{equation}}%
where $I(C')$ is the investment of the \textcolor{black}{reconfigured} cluster $C'$ (\S\ref{sec:cost}) and $\mathcal{R}(C)$ is the set of valid \textcolor{black}{reconfigured} clusters.\footnote{A \textcolor{black}{reconfigured} cluster is \emph{valid} if it stays within the investment budget $B$ and the accelerator chip budget $b$. The cost model checks the investment budget (\S\ref{sec:cost}), and the upper level checks the accelerator chip budget (\S\ref{sec:upper}).}
The set $\mathcal{G}_j$ contains the accelerator machines that hold accelerator chips of type $j$, and the sum $\sum_{g\in\mathcal{G}_j}n'_g$ is the total number of accelerator chips of type $j$ in the \textcolor{black}{reconfigured} cluster.
As the model deployment depends on the \textcolor{black}{reconfigured} cluster, \sys explores \mbox{Equation~\ref{eq:objective}} in two levels: the upper level searches the \textcolor{black}{reconfigured} clusters, and the lower level searches the model deployment that maximizes the serving cost-efficiency of each \textcolor{black}{reconfigured} cluster.
The scheduling algorithm of \sys specifies the search of each level (\S\ref{sec:sched}).

\subsection{Cost Model}
\label{sec:cost}
The cost model computes the cost $K(C')$ and the investment $I(C')$ of the \textcolor{black}{reconfigured} cluster $C'$ in \mbox{Equation~\ref{eq:objective}}.
It prices accelerator chips and interconnect links in one currency so that the two investment paths can be compared.
The currency is dollars over the service lifetime of the cluster.

\vspace{0.25em}

\noindent\textbf{Lifetime cost.}
\sys prices every hardware item by its lifetime cost, following total cost of ownership models\mbox{\cite{barroso2018datacenter,peng2023chipletcloud}}.
The lifetime cost has two parts: (\textbf{\underline{i}}) the acquisition cost, which is paid once; and (\textbf{\underline{ii}}) the electricity cost, which is paid over the service lifetime of the cluster.
For a hardware item $x$ with acquisition cost $c_x$ and power draw $w_x$, the lifetime cost is
{\tighteq
\begin{equation}
\label{eq:lifetime}
\ceq{\kappa_x=c_x+e\,H\,w_x,}
\end{equation}}%
where $H$ is the service lifetime of the cluster in hours and $e$ is the electricity price in dollars per kilowatt-hour.
Analogous to previous work~\cite{jouppi2021tpuv4i,jiang2026cluster}, \sys sets the service lifetime $H$ to three years of continuous use and the electricity price $e$ to \mbox{\$0.15 per kWh}.
For example, a hardware item that draws one kilowatt then adds \$3,942 of electricity to its lifetime cost.
Table~\ref{tab:cost} lists illustrative examples of both costs.

\vspace{0.25em}

\noindent\textbf{Cluster cost.}
The cost $K(C')$ of the \textcolor{black}{reconfigured} cluster $C'$ sums the lifetime costs of its hardware items:
{\tighteq
\begin{equation}
\label{eq:cost}
\ceq{K(C')=\textstyle\sum_{x\in\mathcal{X}(C')}\kappa_x,}
\end{equation}}%
where $\mathcal{X}(C')$ is the set of hardware items of the \textcolor{black}{reconfigured} cluster $C'$: (\textbf{\underline{i}}) every accelerator machine $g$ that holds accelerator chips; (\textbf{\underline{ii}}) its $n'_g$ accelerator chips; and (\textbf{\underline{iii}}) its interconnect link of type $\ell'_g$.
Therefore, adjusting accelerator machines, accelerator chips, or interconnect links directly changes the cost $K(C')$ of the \textcolor{black}{reconfigured} cluster $C'$.

\vspace{0.25em}

\noindent\textbf{Investment.}
The investment $I(C')$ of the \textcolor{black}{reconfigured} cluster $C'$ sums the lifetime costs of the added accelerator machines, the added accelerator chips, and the upgraded interconnect links.
Removing accelerator machines or accelerator chips and downgrading interconnect links count as no investment.

\subsection{Simulator}
\label{sec:sim}
The simulator computes the serving throughput and latency $T(C',d)$ and $\tau(C',d)$ in \mbox{Equation~\ref{eq:objective}}.
It estimates how a \textcolor{black}{reconfigured} cluster serves the workload $W$ under a model deployment so that every candidate can be evaluated without first deploying it on a physical cluster.\looseness=-1

\vspace{0.25em}

\noindent\textbf{Roofline model for computation.}
\sys estimates the execution time of every operation of the target model $M$ with a roofline model\mbox{\cite{williams2009roofline,cao2024moelightning,yao2026opentela}}, which requires only two parameters of an accelerator chip: the effective\footnote{An \emph{effective} value is the value that an accelerator chip or interconnect link delivers to the serving system, which we obtain from profiled steps and which differs from the peak value in its specification.} compute throughput and the effective memory bandwidth.
For every operation $o$ of the target model $M$ (e.g., a linear projection) that needs $f_o$ floating-point operations and $b_o$ bytes of memory access, the execution time on an accelerator chip $x$ is
{\tighteq
\begin{equation}
\label{eq:roofline}
\ceq{t_x(o)=\max\left(f_o/\phi_x,\ b_o/\beta_x\right),}
\end{equation}}%
where $\phi_x$ is the effective compute throughput and $\beta_x$ is the effective memory bandwidth of the accelerator chip $x$.
This model thus enables simulating the \textbf{first investment path}.

\vspace{0.25em}

\noindent\textbf{Latency-bandwidth model for communication.}
An operation that spans several accelerator chips also transfers data over interconnect links (e.g., a TP collective or a KV-cache transfer).
\sys estimates every transfer with a latency-bandwidth model~\cite{thakur2005collective}, which also requires only two parameters of an interconnect link: the effective communication latency and the effective communication bandwidth.
For a transfer of $s$ bytes over an interconnect link $\ell$, the transfer time under the latency-bandwidth model is
{\tighteq
\begin{equation}
\label{eq:transfer}
\ceq{t_\ell(s)=\lambda_\ell+s/\omega_\ell,}
\end{equation}}%
where $\lambda_\ell$ is the effective communication latency and $\omega_\ell$ is the effective communication bandwidth of the interconnect link $\ell$.
When a collective spans several interconnect links (e.g., the ring-based all-gather and reduce-scatter and the all-to-all of NCCL~\cite{nvidia2025nccl} and RCCL~\cite{amd2025rccl}), the transfer time is determined by the lowest communication bandwidth and the sum of the communication latencies of all these interconnect links.
This model thus enables simulating the \textbf{second investment path}.

\vspace{0.25em}

\noindent\textbf{Memory model for feasibility.}
The simulator also models the runtime memory of every instance, which comprises the weights of the target model $M$, the KV cache of its requests, and the activations of its current step~\cite{kwon2023vllm}.
From this runtime memory, the simulator determines the validity of a model deployment and the maximum batch size of each instance.

\vspace{0.25em}

\begin{figure}[t]
\centering
\includegraphics[width=\columnwidth]{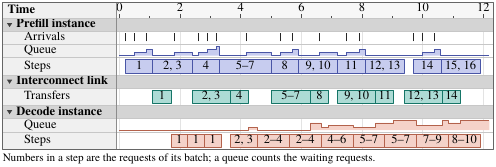}
\caption{Illustrative example of the event-driven simulation. The batch of each step depends on the arrival of the requests and on the availability of the hardware. A prefill step batches the requests that arrived during the previous prefill step, a KV-cache transfer starts when the interconnect link is free, and every decode step admits waiting requests up to its maximum batch size and releases finished requests~\cite{yu2022orca}.}
\label{fig:sim}
\end{figure}
\noindent\textbf{Event-driven simulation for serving.}
\mbox{Equations~\ref{eq:roofline}} and~\ref{eq:transfer} give the time of one operation and of one transfer, whereas the serving throughput also depends on how the requests of the workload $W$ arrive and are batched.
Analogous to previous work~\cite{yao2026opentela}, \sys therefore replays the workload $W$ on the model deployment $d$ as a sequence of events, which follows how existing serving systems process requests~\cite{yu2022orca,kwon2023vllm,zhong2024distserve}.
The replay advances from one event to the next, where an event is the arrival of a request, the end of a step,\footnote{A \emph{step} is one pass of the target model over a batch of requests on an instance: a prefill step processes the prompts of the batch, and a decode step produces one token for each request of the batch. A step also includes a serving engine cost outside the operations of the target model (e.g., batch scheduling and token sampling), which we obtain from profiled steps.} or the end of a KV-cache transfer.
At every event, each idle instance or interconnect link starts its next step or KV-cache transfer, and \mbox{Equations~\ref{eq:roofline}} and~\ref{eq:transfer} determine when it ends.
\mbox{Figure~\ref{fig:sim}} shows an illustrative example.
The replay yields the serving throughput and latency $T(C',d)$ and $\tau(C',d)$ that \mbox{Equation~\ref{eq:objective}} needs for the model deployment $d$ and the workload $W$.
Additionally, the replay yields the utilization of every accelerator chip and interconnect link (the ratio of the throughput that it delivers during the replay to its maximum throughput~\cite{chowdhery2023palm,benson2010network}), which guides the \textcolor{black}{reconfigured} cluster search (\S\ref{sec:upper}).

\subsection{Scheduling Algorithm}
\label{sec:sched}
The scheduling algorithm selects the \textcolor{black}{reconfigured} cluster $C'^{*}$ and the model deployment $d^{*}$ in \mbox{Equation~\ref{eq:objective}}.
It searches the two decisions at two levels so that every \textcolor{black}{reconfigured} cluster is judged by its best model deployment (\textbf{Findings~\ref{find:cluster} and~\ref{find:deploy}}):
\begin{itemize}[leftmargin=*,topsep=0.25em,itemsep=0.25em,parsep=0pt,partopsep=0pt]
\item \textbf{Upper level.} \sys explores candidate \textcolor{black}{reconfigured} clusters of the existing cluster $C$ and returns the \textcolor{black}{reconfigured} cluster with the highest serving cost-efficiency (\S\ref{sec:upper}).
\item \textbf{Lower level.} \sys explores candidate model deployments of each \textcolor{black}{reconfigured} cluster $C'$ and returns the model deployment with the highest serving cost-efficiency (\S\ref{sec:lower}).
\end{itemize}

\subsubsection{Upper Level: Tree Search}
\label{sec:upper}
The upper level adopts tree search~\cite{russell2021aima} to explore the candidate \textcolor{black}{reconfigured} clusters of the existing cluster $C$.

\vspace{0.25em}

\noindent\textbf{Search tree.}
The search tree consists of a root, edges, and nodes.
The root is the existing cluster $C$, an edge is one adjustment along an investment path, and a node is a \textcolor{black}{reconfigured} cluster $C'=(N',L')$ \textcolor{black}{of $G'$ accelerator machines, where the sets $N'$ and $L'$ give its accelerator chips and interconnect links (\S\ref{sec:formulation})}.
The children $\mathcal{A}(C')\subseteq\mathcal{R}(C)$ of a node $C'$ are the \textcolor{black}{reconfigured} clusters that its edges lead to\textcolor{black}{, where $\mathcal{R}(C)$ is the set of valid \textcolor{black}{reconfigured} clusters}.
An adjustment of a node $C'$ leads to a child in $\mathcal{A}(C')$ and takes one of three forms: (\textbf{\underline{i}}) it adds or removes accelerator chips within an accelerator machine $g$ (\textcolor{black}{its number of accelerator chips} $n'_g$ increases or decreases); (\textbf{\underline{ii}}) it adds or removes an accelerator machine $g$ with its $n'_g$ accelerator chips (a new $g=G'+1$, or $n'_g=0$); or (\textbf{\underline{iii}}) it upgrades or downgrades the interconnect link of an accelerator machine $g$ (\textcolor{black}{its interconnect link} $\ell'_g$ changes to another type in \textcolor{black}{the set} $\mathcal{L}$ \textcolor{black}{of available interconnect link types}).
The search tree therefore contains every valid \textcolor{black}{reconfigured} cluster in $\mathcal{R}(C)$.
Different sequences of adjustments that reach the same \textcolor{black}{reconfigured} cluster lead to the same node.

\begin{figure}[t]
\centering
\includegraphics[width=\columnwidth]{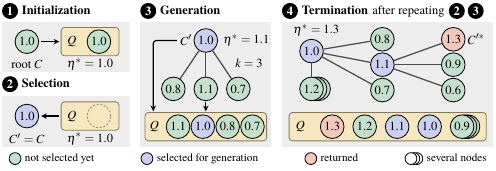}
\caption{Illustrative example of the cost-based backtracking search \textcolor{black}{that selects up to} $m=2$ \textcolor{black}{nodes in every repetition, generates up to} $k=3$ \textcolor{black}{new children of each selected node, and uses a threshold} $\alpha=0.9$, where every node carries its score. \sys first selects the root $C$ and generates three children. As the root $C$ still ranks second in the queue $Q$, \sys then selects it again together with the node with the score $1.1$. \sys returns the node with the score $1.3$ as the \textcolor{black}{reconfigured} cluster $C'^{*}$ with its model deployment $d^{*}$.}
\label{fig:search}
\end{figure}

\vspace{0.25em}

\noindent\textbf{Search algorithm.}
\sys explores the search tree with a cost-based backtracking search~\cite{jia2019metaflow,jia2019taso}, where the score $\eta(C')$ of a node $C'$ is its serving cost-efficiency that the lower level returns (\S\ref{sec:lower}).
The algorithm maintains a queue $Q$ of nodes and the highest score $\eta^{*}$ found so far, and it has four steps:
\begin{itemize}[leftmargin=*,topsep=0.25em,itemsep=0.25em,parsep=0pt,partopsep=0pt]
\item \textbf{Initialization.} \sys obtains the score $\eta(C)$ of the root $C$. \sys then puts the root $C$ into the queue $Q$ as its only node and sets the highest score $\eta^{*}=\eta(C)$.
\item \textbf{Selection.} \sys considers up to $m\ge1$ nodes with the highest scores from the queue $Q$. Among them, a node $C'$ is selected only if $\eta(C')\ge\alpha\,\eta^{*}$ for a threshold $\alpha\in(0,1]$.
\item \textbf{Generation.} \sys applies adjustments to every selected node $C'$ to generate up to $k\ge1$ new children in $\mathcal{A}(C')$. \sys then obtains the score of every child that has no score yet, updates the highest score $\eta^{*}$ found so far, and puts these children and the node $C'$ into the queue $Q$, where the node $C'$ is ranked together with its children.
\item \textbf{Termination.} \sys repeats the selection and generation steps until the highest score $\eta^{*}$ remains unchanged for a pre-defined number of repetitions (e.g., $20$). \sys finally returns the node with the highest score $\eta^{*}$ as the \textcolor{black}{reconfigured} cluster $C'^{*}$ with its model deployment $d^{*}$.
\end{itemize}
A smaller threshold $\alpha$, a larger $m$, or a larger $k$ makes \sys explore the search tree more broadly in every repetition, which lowers the risk of stopping at a local optimum (\textbf{Finding~\ref{find:path}}).
Figure~\ref{fig:search} illustrates the four steps with an example.

\begin{figure}[t]
\centering
\includegraphics[width=\columnwidth]{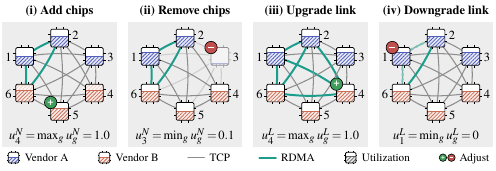}
\caption{Illustrative example of the guided node adjustments. A high utilization $u^N_g$ of an accelerator chip leads \sys to (\textbf{\underline{i}}) add an accelerator chip, and a low one to (\textbf{\underline{ii}}) remove it. A high utilization $u^L_g$ of its interconnect link leads \sys to (\textbf{\underline{iii}}) upgrade it, and a low one to (\textbf{\underline{iv}}) downgrade it.}
\label{fig:guide}
\end{figure}

\vspace{0.25em}

\noindent\textbf{Guided node adjustments.}
\sys guides the adjustments of a selected node $C'$ by the utilization that the lower level returns (\S\ref{sec:lower}).
Let $u^N_g$ and $u^L_g$ be the utilization of the accelerator chips and of the interconnect link of accelerator machine $g$ in the node $C'$.
A high utilization marks a bottleneck, whereas a low utilization marks hardware that the workload $W$ leaves underutilized (\textbf{Findings~\ref{find:chips} and~\ref{find:links}}).
\sys therefore assigns every adjustment a priority: (\textbf{\underline{i}}) $u^N_g$ for adding accelerator chips to accelerator machine $g$ or to a new accelerator machine; (\textbf{\underline{ii}}) $1-u^N_g$ for removing accelerator chips from accelerator machine $g$ or removing accelerator machine $g$; (\textbf{\underline{iii}}) $u^L_g$ for upgrading its interconnect link; and (\textbf{\underline{iv}}) $1-u^L_g$ for downgrading its interconnect link.
\sys applies the top-$k$ adjustments by priority that have not yet been applied to the selected node $C'$.
An adjustment is applied only if the accumulated adjustments to the existing cluster $C$ satisfy the constraints of the investment budget $B$ and the accelerator chip budget $b$ in \mbox{Equation~\ref{eq:objective}}.
Figure~\ref{fig:guide} shows an illustrative example.

\vspace{0.25em}

\noindent\textbf{Accelerator chip selection in node adjustments.}
\sys decides the type of the accelerator chips of a new accelerator machine based on the utilization, the model deployment, and the lookup table\footnote{The \emph{lookup table} records the optimal parallelism strategy and the corresponding serving throughput of a single instance for every type of accelerator chip, resource allocation, and instance type (detailed in \S\ref{sec:lower}).} that the lower level provides (\S\ref{sec:lower}).
The decision is made in three steps: (\textbf{\underline{i}}) \sys identifies the accelerator chips with a high utilization as the bottleneck; (\textbf{\underline{ii}}) it reads from the model deployment the instance type (prefill, decode, or colocated) that runs on these accelerator chips; and (\textbf{\underline{iii}}) it selects from the lookup table the type of accelerator chip within the two budgets that serves this instance type with the highest serving cost-efficiency (\textbf{Finding~\ref{find:phases}}).
This guided selection further avoids an exhaustive enumeration of the available types of accelerator chips in every adjustment.

\subsubsection{Lower Level: Progressive Search}
\label{sec:lower}
The lower level adopts progressive search~\cite{liu2018progressive} to explore the candidate model deployments of a \textcolor{black}{reconfigured} cluster $C'$.

\vspace{0.25em}

\noindent\textbf{Progressive steps.}
Enumerating the model deployments $d=(a,r,p)$ (\S\ref{sec:formulation}) of a cross-vendor cluster directly faces a huge search space and is NP-hard~\cite{jiang2023hexgen}.
Therefore, \sys decouples the search into two steps: (\textbf{\underline{i}}) it constructs a lookup table by precomputing the parallelism strategies $p$; and (\textbf{\underline{ii}}) it enumerates different instance types $a$ and resource allocations $r$ on the \textcolor{black}{reconfigured} cluster $C'$ with the lookup table.

\vspace{0.25em}

\noindent\textbf{Lookup table construction.}
Different parallelism strategies perform differently across resource allocations $r$, instance types $a$, and especially types of accelerator chips.
Therefore, \mbox{\sys} precomputes the optimal parallelism strategy $p^{*}$ (e.g., a hybrid of TP, PP, and EP) of a single instance for every $r$, $a$, and type of accelerator chip with the simulator (\S\ref{sec:sim})\footnote{Analogous to DistServe~\cite{zhong2024distserve}, \sys raises the request rate of every parallelism strategy in the simulator until the latency requirement $\tau_W$ is violated (i.e., the latency of the instance exceeds $\tau_W$), takes the highest request rate that it sustains as its serving throughput, and regards the parallelism strategy with the highest serving throughput as \emph{optimal}.}, and records $p^{*}$ together with the corresponding serving throughput in a lookup table.
The lookup table records only the valid entries, whose resource allocation satisfies the minimum runtime memory requirement of the instance under the memory model of the simulator (\S\ref{sec:sim}).
\sys builds the lookup table once and reuses it in every node $C'$ of the tree search (\S\ref{sec:upper}).

\begin{figure}[t]
\centering
\includegraphics[width=\columnwidth]{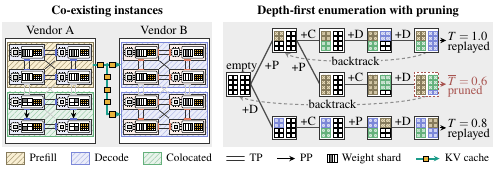}
\caption{Illustrative example of the model deployment enumeration. (\textbf{\underline{left}}) The accelerator chips of vendor A host a prefill instance ($\mathrm{TP}=4$) and a colocated instance ($\mathrm{TP}=\mathrm{PP}=2$), and those of vendor B host two decode instances ($\mathrm{TP}=4$). (\textbf{\underline{\smash{right}}}) Each expansion adds a prefill (P), decode (D), or colocated (C) instance. \sys replays the first expanded model deployment and prunes the second, as its upper bound $\overline{T}(d)$ does not exceed the serving throughput $T$ of the first.}
\label{fig:lower}
\end{figure}

\vspace{0.25em}

\noindent\textbf{Model deployment enumeration.}
Existing cross-vendor serving systems typically assign one instance type to all accelerator chips of a vendor~\cite{moreh2026crossvendor,wei2026hmaserve}, whereas \sys lets the prefill, decode, and colocated instances coexist on every type of accelerator chip (\textbf{Findings~\ref{find:phases}, \ref{find:cluster}, and~\ref{find:deploy}}). An illustrative example is shown in Figure~\ref{fig:lower} (left).
With the lookup table, \sys enumerates the valid model deployments $d=(a,r,p)$ of the \textcolor{black}{reconfigured} cluster $C'$ with a depth-first search~\cite{russell2021aima} over these instance types in the following four steps:
\begin{itemize}[leftmargin=*,topsep=0.25em,itemsep=0.25em,parsep=0pt,partopsep=0pt]
\item \textbf{Initialization.} \sys starts the depth-first search from a model deployment $d$ without any instance.
\item \textbf{Expansion.} \sys iteratively adds an instance with an instance type $a$, a resource allocation $r$, and the optimal parallelism strategy $p^{*}$ from the lookup table until the \textcolor{black}{reconfigured} cluster $C'$ cannot host another instance.
\item \textbf{Replay.} \sys replays the workload $W$ on the expanded model deployment $d$ with the simulator (\S\ref{sec:sim}) to obtain its serving throughput and latency $T(C',d)$ and $\tau(C',d)$. \sys then keeps the model deployment with the highest serving throughput that satisfies the latency requirement.\footnote{Although the lookup table ensures that every instance meets the latency requirement on its own, the latency $\tau(C',d)$ also includes the KV-cache transfers between the prefill and decode instances over the interconnect links, so \sys still checks $\tau(C',d)<\tau_W$ in the replay.}
\item \textbf{Termination.} \sys backtracks and repeats the expansion and replay steps until the depth-first search has exhausted the valid model deployments $\mathcal{D}(C')$. \sys finally returns the model deployment $d$ with the highest serving cost-efficiency $\eta(C')$ under the cost model (\S\ref{sec:cost}) and the corresponding utilization to the upper level (\S\ref{sec:upper}).
\end{itemize}

\vspace{0.25em}

\noindent\textbf{Upper-bound pruning.}
Replaying every valid model deployment is costly.
\sys therefore prunes the search with an upper bound $\overline{T}(d)$ on the serving throughput of a model deployment $d$.
Let $T_{\mathrm{co}}$, $T_{\mathrm{pre}}$, and $T_{\mathrm{dec}}$ be the total serving throughputs of its colocated, prefill, and decode instances in the lookup table.
The upper bound is $\overline{T}(d)=T_{\mathrm{co}}+\min(T_{\mathrm{pre}},T_{\mathrm{dec}})$, as the prefill and decode instances limit each other (\textbf{Finding~\ref{find:chips}}).
\sys then replays a model deployment only if its upper bound exceeds the highest serving throughput replayed so far.
Additionally, \sys applies a subtree bound: it stops expanding a partial model deployment when its upper bound, plus the number of free accelerator chips times the highest serving throughput per accelerator chip in the lookup table, does not exceed the highest serving throughput replayed so far.
Moreover, \sys prunes every model deployment that contains either prefill or decode instances but not both, as neither instance type can complete a request alone.
Figure~\ref{fig:lower} (right) shows an illustrative example of the depth-first search.

\begin{algorithm}[t]
\algtitle{Two-Level Scheduling Workflow}\label{alg:workflow}
\small\raggedright
\begin{algorithmic}[1]
\State \textbf{Input:} $M$: target model; $W$: workload; $\tau_W$: latency requirement; $C$: existing cross-vendor cluster; $B$, $b$: investment budget and accelerator chip budget of every type
\State \textbf{Output:} $C'^{*}$: \textcolor{black}{reconfigured} cluster; $d^{*}$: model deployment
\State \textbf{Intermediate:} $C'$: \textcolor{black}{reconfigured} cluster; $d$: model deployment; $\eta(C')$: serving cost-efficiency of \textcolor{black}{reconfigured} cluster $C'$; \mbox{$\eta^{*}$: highest} serving cost-efficiency; $u^N_g$, $u^L_g$: accelerator chip and interconnect link utilization of accelerator machine $g$
\State $C'\gets C$; $\eta^{*}\gets0$\quad\algcmt{Initialize variables}\label{alg:init}
\While{true}
\State \algcmt{Optimize model deployment (\S\ref{sec:lower})}
\State $(d,\eta(C'),u^N_g,u^L_g)\gets\Call{ProgressiveSearch}{C',M,W,\tau_W}$\label{alg:ps}
\State \algcmt{Keep the best reconfigured cluster}
\State \textbf{if} $\eta(C')>\eta^{*}$ \textbf{then} $(C'^{*},d^{*},\eta^{*})\gets(C',d,\eta(C'))$\label{alg:best}
\State \algcmt{Explore reconfigured clusters (\S\ref{sec:upper})}
\State $C'\gets\Call{TreeSearch}{C',\eta(C'),u^N_g,u^L_g,B,b}$\label{alg:ts}
\State \algcmt{Terminate upon convergence (\S\ref{sec:upper})}
\If{$\eta^{*}$ has converged}\label{alg:term}
\State \textbf{break}
\EndIf
\EndWhile
\State \textbf{Return} $(C'^{*},d^{*})$\label{alg:ret}
\end{algorithmic}
\kern2pt\hrule
\end{algorithm}
\subsubsection{Putting It Together}
\label{sec:together}
Algorithm~\ref{alg:workflow} shows how the upper level (\S\ref{sec:upper}) and the lower level (\S\ref{sec:lower}) of \sys interact.
\sys starts from the existing cluster $C$ as the first reconfigured cluster $C'$ (line~\ref{alg:init}).
The lower level takes a reconfigured cluster $C'$ and returns its model deployment $d$, serving cost-efficiency $\eta(C')$, and utilization $u^N_g$ and $u^L_g$ (line~\ref{alg:ps}).
The upper level takes the current reconfigured cluster with its serving cost-efficiency and utilization and then generates the next reconfigured cluster for the lower level (line~\ref{alg:ts}).
\sys repeats this interaction until the highest serving cost-efficiency $\eta^{*}$ converges, and then returns the corresponding reconfigured cluster $C'^{*}$ and its model deployment $d^{*}$ (lines~\ref{alg:term} and~\ref{alg:ret}).

\section{Implementation}
\label{sec:impl}
\rev{We implement \sys on top of vLLM~\cite{kwon2023vllm} on both NVIDIA and AMD GPUs with NCCL and RCCL~\cite{nvidia2025nccl,amd2025rccl} for collective communication. \sys runs the same version of vLLM (v0.33.0) on the accelerator chips of both vendors, with its CUDA~13.0 build on the NVIDIA GPUs and its ROCm~7.2 build on the AMD GPUs. Every instance therefore follows the same scheduling, batching, and KV-cache management of vLLM on the accelerator chips of either vendor.}

\vspace{0.25em}

\noindent\textbf{Cross-vendor communication.}
We transfer the KV cache between accelerator machines of different vendors with UCCL~\cite{zhou2025uccl}, which runs over TCP interconnect links with its TCP transport and over RDMA interconnect links with its RoCE transport.
Establishing a connection takes three steps on either transport: (\textbf{\underline{i}}) each instance creates a UCCL endpoint for every accelerator chip on the NIC of its accelerator machine; (\textbf{\underline{ii}}) the two instances exchange the metadata of their endpoints out of band and connect them; and (\textbf{\underline{iii}}) each instance registers the memory of its KV cache with its endpoint, so that the prefill instance writes the KV cache into the memory of the decode instance.
Over RDMA, this write is a one-sided RDMA operation.
Upgrading an interconnect link from TCP to RDMA therefore changes only the transport of UCCL and leaves the serving system unchanged.
vLLM~\cite{kwon2023vllm} reaches UCCL through the NIXL transfer library, which supports UCCL as one of its backends.

\vspace{0.25em}

\noindent\textbf{Simulator.}
We implement the simulator of \sys (\S\ref{sec:sim}) on top of the simulator of OpenTela~\cite{yao2026opentela}.
We add the following three implementations to reduce the estimation error and the simulation time: (\textbf{\underline{i}}) for mixture-of-experts models, the simulator computes only the experts that every token of a batch is routed to and reads the weights of only the expected number of distinct experts among them, which makes the estimation of the step time of these models more accurate; (\textbf{\underline{ii}}) for batches whose requests differ in length, the simulator computes the linear layers from the total tokens of the batch and the attention from the context tokens of every request, which makes the estimation of the step time of these batches more accurate; and (\textbf{\underline{iii}}) for the replay, the simulator keeps its events in a priority queue and advances consecutive decode steps of an unchanged batch together in one event, which makes the simulation of the workload faster.
Appendix~\ref{app:sim} details the further implementations of the simulator (e.g., the simulation of prefix caching and chunked prefill).

\section{Evaluation}
\label{sec:eval}
We design the evaluation to answer three research questions:
\begin{itemize}[leftmargin=*,topsep=0.25em,itemsep=0.25em,parsep=0pt,partopsep=0pt,beginpenalty=10000]
\item \textbf{RQ1:} \emph{How does \textup{\sys} compare with existing systems in serving cost-efficiency across models and workloads?}
\item \textbf{RQ2:} \emph{How does each of the two investment paths contribute to the serving cost-efficiency of \textup{\sys}?}
\item \textbf{RQ3:} \emph{How does \textup{\sys} perform in search efficiency, search effectiveness, and simulation accuracy?}
\end{itemize}

\subsection{Experimental Setup}
\label{sec:setup}
\noindent\textbf{Existing clusters.}
We start from two existing cross-vendor clusters: (\textbf{\underline{i}}) \textbf{Cluster 1} holds \hw{8$\times$NVIDIA \mbox{A100-80G}} GPUs and \hw{8$\times$AMD \mbox{MI250-128G}} GPUs (two machines); and (\textbf{\underline{ii}}) \textbf{Cluster 2} holds \hw{8$\times$NVIDIA \mbox{A100-80G}}, \hw{8$\times$AMD \mbox{MI250-128G}} (two machines), \hw{8$\times$NVIDIA \mbox{H200-141G}}, and \hw{8$\times$AMD \mbox{MI300X-192G}} GPUs.
The interconnect links within an accelerator machine are NVLink at 600\,GB/s for the A100 GPUs and 900\,GB/s for the H200 GPUs~\cite{nvidia2026a100page,nvidia2026h200page}, and Infinity Fabric with eight links at 100\,GB/s per link for the MI250 GPUs and 128\,GB/s per link for the MI300X GPUs~\cite{amd2026mi250page,amd2026mi300xpage}.
\rev{The interconnect links between the accelerator machines of both existing clusters are TCP-class Ethernet interconnect links of 10\,Gbps.} \rev{The RDMA interconnect links over RoCE are \mbox{200\,Gbps per NIC in the \textcolor{black}{reconfigured} clusters.}}

\vspace{0.25em}

\noindent\textbf{Models and workloads.}
We evaluate the dense 70B and the mixture-of-experts 122B (\S\ref{sec:char}).
We use three workloads: (\textbf{\underline{i}}) GitHub Copilot Coding Agent~\cite{liu2026copilottraces}, a coding agent workload with long prompts; (\textbf{\underline{ii}}) OpenSWE~\cite{ahmad2026openswetraces}, a coding agent workload with multi-turn sessions; and (\textbf{\underline{iii}}) WritingPrompts~\cite{fan2018hierarchical}, a story-writing workload with short prompts and long stories.
The latency requirement $\tau_W$ bounds the TTFT and the time per output token (TPOT) at the 90th percentile.
By default, we set them to 30\,s and 0.2\,s for GitHub Copilot Coding Agent and OpenSWE and to 2\,s and 0.15\,s for WritingPrompts.

\vspace{0.25em}

\noindent\textbf{Baseline systems.}
We compare \sys with three baselines that serve the target model on the existing cluster without \textcolor{black}{reconfiguring} it, and with two ablated variants of \sys.
(\textbf{\underline{i}}) \textcolor{black}{\textbf{Helix}~\cite{mei2025helix} serves a model with colocated instances over GPUs of different types within one vendor, and we extend it to cross-vendor clusters with its best colocated model deployment on the existing cluster.}
(\textbf{\underline{ii}}) \textcolor{black}{\textbf{DistServe}~\cite{zhong2024distserve} serves a model with prefill and decode instances, and we extend it to cross-vendor clusters~\cite{wang2026demystifyinghetero,chen2025multivendor} with its best PD disaggregated model deployment on the existing cluster.}
(\textbf{\underline{iii}}) \textcolor{black}{\textbf{Opt-Deploy}} optimizes the model deployment for the existing cluster with the lower level of the scheduling algorithm of \sys (\S\ref{sec:lower})\textcolor{black}{, which enables the coexistence of prefill, decode, and colocated instances}.
(\textbf{\underline{iv}}) \mbox{\textbf{\textsc{Refit}-Chips}} \textcolor{black}{reconfigures} the existing cluster with only the first investment path.
(\textbf{\underline{v}}) \mbox{\textbf{\textsc{Refit}-Links}} \textcolor{black}{reconfigures} the existing cluster with only the second investment path.

\vspace{0.25em}

\noindent\textbf{Budgets.}
By default, we set the investment budget $B$ to \$300,000 for both existing clusters.
We set the accelerator chip budget $b$ to 16 accelerator chips of each of the types that the corresponding existing cluster holds.

\vspace{0.25em}

\noindent\textbf{Metrics.}
We report the serving cost-efficiency in thousand tokens per dollar of lifetime cost as the main metric, where the serving throughput is the highest token rate that a cluster sustains within the latency requirement (\S\ref{sec:background}).

\subsection{End-to-End Evaluation (RQ1)}
\label{sec:e2e}
\begin{figure}[t]
\centering
\includegraphics[width=\columnwidth]{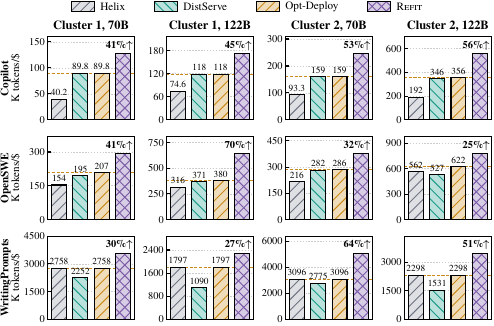}
\caption{Serving cost-efficiency of \textcolor{black}{Helix}, \textcolor{black}{DistServe}, \mbox{\textcolor{black}{Opt-Deploy}}, and \sys for 70B and 122B on the three workloads on Cluster 1 and Cluster 2. The label on the bar of \sys is its improvement over \mbox{\textcolor{black}{Opt-Deploy}}.}
\label{fig:rq1}
\end{figure}

\noindent\textbf{End-to-end serving cost-efficiency.}
We evaluate 12 settings, which combine the two models, the three workloads, and the two existing clusters (\S\ref{sec:setup}), and compare the serving cost-efficiency of \sys with that of the three baselines (Figure~\ref{fig:rq1}).
\mbox{\textcolor{black}{Opt-Deploy}} matches or exceeds \textcolor{black}{Helix and DistServe} in every setting, as it optimizes the model deployment for each setting.
\sys improves the serving cost-efficiency over \mbox{\textcolor{black}{Opt-Deploy}} in all 12 settings, by 25\% to 70\% and by 45\% on average.
For example, for 122B on GitHub Copilot Coding Agent on Cluster 2, \sys removes the A100 GPUs and the MI250 GPUs, adds H200 GPUs, and upgrades the interconnect links to RDMA, which improves the serving cost-efficiency by 56\%.
With the investment budget, \sys outperforms all three baselines in every setting for three reasons: (\textbf{\underline{i}}) it replaces the accelerator chips that are less cost-efficient for the target model and workload with more cost-efficient ones; (\textbf{\underline{ii}}) it upgrades the interconnect links where the KV-cache transfer limits PD across accelerator machines; and (\textbf{\underline{iii}}) it optimizes the model deployment for the \textcolor{black}{reconfigured} cluster, whereas the baselines optimize the model deployment only for the existing cluster.
The improvement is similar on the two existing clusters, where it reaches 42\% on average on Cluster 1 \mbox{and 47\% on average on Cluster 2.}

\vspace{0.25em}
\begin{figure}[t]
\centering
\includegraphics[width=\columnwidth]{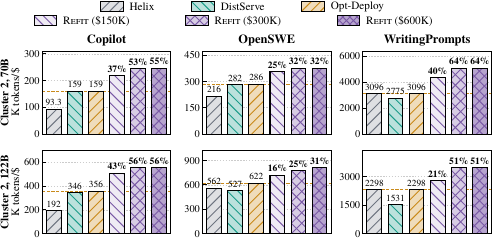}
\caption{Serving cost-efficiency of the three baselines and of \sys \textcolor{black}{for 70B and 122B} with investment budgets of \$150,000, \$300,000, and \$600,000 on Cluster 2. The label on a bar of \sys is its improvement over \mbox{\textcolor{black}{Opt-Deploy}}.}
\label{fig:rq1budget}
\end{figure}
\noindent\textbf{Investment budget.}
We vary the investment budget on Cluster 2 (Figure~\ref{fig:rq1budget}).
\begin{table}[t]
\caption{\textcolor{black}{Reconfigured} cluster and model deployment of \sys for 70B on GitHub Copilot Coding Agent on Cluster 2 with investment budgets of \$150,000 and \$300,000, which improve the serving cost-efficiency over \mbox{\textcolor{black}{Opt-Deploy}} by 37\% and 53\%. $x$P, $y$D, and $z$C denote $x$ prefill, $y$ decode, and $z$ colocated instances, and Send/recv states how the instances of each accelerator machine transfer the KV cache.}
\label{tab:budgetdeploy}
\centering
\footnotesize
\newcommand{\budgettable}{\begin{tabular}{l|c|c|l|c|c|l}
\hline
 & \multicolumn{3}{c|}{\textbf{\$150,000}} & \multicolumn{3}{c}{\textbf{\$300,000}} \\ \cline{2-7}
\textbf{Machine} & \textbf{Chips} & \textbf{Inst.} & \textbf{Send/recv} & \textbf{Chips} & \textbf{Inst.} & \textbf{Send/recv} \\ \hline
A100 & 8 & 2P & RDMA send & 12 & 3P & RDMA send \\ \hline
H200 & 8 & 1P2D & intra-machine & 6 & 1P1D & intra-machine \\ \hline
MI300X & 10 & 1D1C & RDMA recv & 14 & 3D & RDMA recv \\ \hline
\end{tabular}}
\setlength{\tabcolsep}{0pt}\setbox0\hbox{\budgettable}%
\setlength{\tabcolsep}{\dimexpr(\linewidth-\wd0)/14\relax}%
\budgettable
\end{table}
With \$150,000, \$300,000, and \$600,000, \sys improves the serving cost-efficiency over \mbox{\textcolor{black}{Opt-Deploy}} by 30\%, 47\%, and 48\% on average.
For example, for 70B on GitHub Copilot Coding Agent with an investment budget of \$150,000, \sys adds two MI300X GPUs and serves with both PD and a colocated instance.
With an investment budget of \$300,000, \sys adds four A100 GPUs and six MI300X GPUs and serves with PD on all accelerator chips.
However, a higher investment budget does not always raise the serving cost-efficiency, as the accelerator chip budget and the latency requirement limit the serving throughput that additional accelerator chips provide.
For example, for 122B on WritingPrompts with an investment budget of \$600,000, \sys uses all 16 MI300X GPUs that the accelerator chip budget allows, and adding two H200 GPUs would raise the serving throughput by 7\% but the cost by 15\%.
Different investment budgets result in different \textcolor{black}{reconfigured} clusters and model deployments, as demonstrated in Table~\ref{tab:budgetdeploy}.

\vspace{0.25em}
\begin{figure}[t]
\centering
\includegraphics[width=\columnwidth]{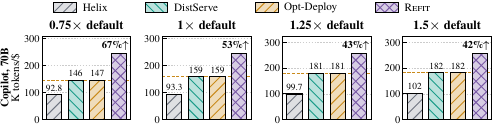}
\caption{Serving cost-efficiency of the three baselines and of \sys for 70B on GitHub Copilot Coding Agent on Cluster 2 under latency requirements from 0.75$\times$ to 1.5$\times$ the default.}
\label{fig:rq1latency}
\end{figure}
\noindent\textbf{Latency requirement.}
We scale the latency requirement from 0.75$\times$ to 1.5$\times$ the default on Cluster 2 (Figure~\ref{fig:rq1latency}).
\sys outperforms the three baselines at every latency requirement, by 45\% to 50\% on average over \mbox{\textcolor{black}{Opt-Deploy}}.
A stricter latency requirement increases the improvement of \sys, as \sys \textcolor{black}{co-optimizes} the \textcolor{black}{reconfigured} cluster and the model deployment and thus allocates more of the cost-efficient accelerator chips to the limiting phase.
For example, for 70B on GitHub Copilot Coding Agent, the improvement grows from 42\% at 1.5$\times$ the default to 67\% at 0.75$\times$, where decode is the limiting phase and \sys adds more MI300X GPUs to the \textcolor{black}{reconfigured} cluster and uses them for decode.

\vspace{0.25em}
\begin{table}[t]
\caption{Compute (Comp.), memory (Mem.), and interconnect link (Link) utilization of every accelerator machine under \mbox{\textcolor{black}{Opt-Deploy}} and \sys for 122B on GitHub Copilot Coding Agent on Cluster 2. \textcolor{black}{$x$P, $y$D, and $z$C denote prefill, decode, and colocated instances}, and bold numbers mark the bottleneck.}
\label{tab:utilization}
\centering
\fontsize{7.5}{9}\selectfont
\newcommand{\utiltable}{\begin{tabular}{l|c|c|c|c|l|c|c|c|c}
\hline
\multicolumn{5}{c|}{\textbf{\mbox{\textcolor{black}{Opt-Deploy}} (TCP)}} & \multicolumn{5}{c}{\textbf{\textsc{Refit} (RDMA)}} \\ \hline
\textbf{Machine} & \textbf{Inst.} & \textbf{Comp.} & \textbf{Mem.} & \textbf{Link} & \textbf{Machine} & \textbf{Inst.} & \textbf{Comp.} & \textbf{Mem.} & \textbf{Link} \\ \hline
8 A100 & 1D1C & 99\% & 80\% & 45\% & 8 H200 & 2D & 100\% & 90\% & 28\% \\ \hline
8 MI250 & 1P1D & \textbf{80\%} & \textbf{46\%} & \textbf{100\%} & 4 H200 & 2P & 98\% & 89\% & 36\% \\ \hline
8 H200 & 1P2D & 100\% & 92\% & 44\% & 4 MI300X & 2D & 100\% & 89\% & 7\% \\ \hline
8 MI300X & 1P3D & 98\% & 83\% & \textbf{98\%} & \multicolumn{5}{c}{A100 and MI250 removed} \\ \hline
\end{tabular}}
\setlength{\tabcolsep}{0pt}\setbox0\hbox{\utiltable}\typeout{UTILWIDTH \the\wd0\space of \the\linewidth}%
\setlength{\tabcolsep}{\dimexpr(\linewidth-\wd0)/20\relax}%
\utiltable
\end{table}
\noindent\textbf{Utilization.}
We analyze the utilization of the accelerator chips and the interconnect links for 122B on GitHub Copilot Coding Agent on Cluster 2 (Table~\ref{tab:utilization}).
Under \textcolor{black}{the} \mbox{\textcolor{black}{Opt-Deploy}} \textcolor{black}{baseline}, the TCP interconnect links are the bottleneck, as those of the MI250 and the MI300X accelerator machines reach a utilization of 100\% and 98\%.
The prefill instance on the MI250 GPUs thus delivers only 60\% of its maximum throughput, which leaves the MI250 GPUs at a compute utilization of 80\% and a memory utilization of 46\%.
\sys removes this bottleneck by upgrading the interconnect links to RDMA.
In the \textcolor{black}{reconfigured} cluster, the utilization of the interconnect links stays at or below 36\% and the compute utilization of every accelerator machine reaches at least 98\%.

\subsection{Ablation Study (RQ2)}
\label{sec:ablation}
\begin{figure}[t]
\centering
\includegraphics[width=\columnwidth]{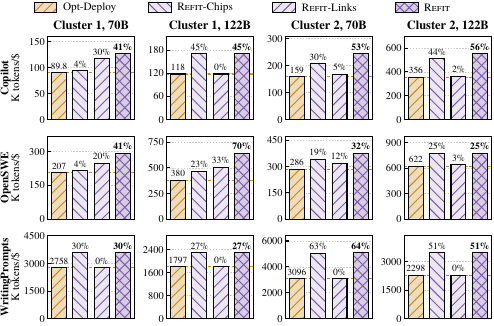}
\caption{Serving cost-efficiency of \textcolor{black}{the} \mbox{\textcolor{black}{Opt-Deploy}} \textcolor{black}{baseline}, \mbox{\textsc{Refit}-Chips}, \mbox{\textsc{Refit}-Links}, and \sys for 70B and 122B on the three workloads on Cluster 1 and Cluster 2. The label on a bar is its improvement over \mbox{\textcolor{black}{Opt-Deploy}}.}
\label{fig:rq2}
\end{figure}
\noindent\textbf{Contribution of each investment path.}
We compare \sys with \mbox{\textsc{Refit}-Chips} and \mbox{\textsc{Refit}-Links} on the 12 settings (Figure~\ref{fig:rq2}).
On average, \mbox{\textsc{Refit}-Chips}, \mbox{\textsc{Refit}-Links}, and \sys improve the serving cost-efficiency over \mbox{\textcolor{black}{Opt-Deploy}} by 31\%, 9\%, and 45\%.
Neither investment path dominates, as \mbox{\textsc{Refit}-Chips} improves more in 9 settings and \mbox{\textsc{Refit}-Links} in 3.
For example, for 70B on GitHub Copilot Coding Agent on Cluster 1, \mbox{\textsc{Refit}-Links} improves the serving cost-efficiency by 30\% and \mbox{\textsc{Refit}-Chips} by 4\%, as the KV-cache transfer over the TCP interconnect links limits PD across the accelerator machines.
Moreover, the two investment paths reinforce each other, as \sys exceeds both variants in 7 settings.
For example, for 122B on OpenSWE on Cluster 1, \mbox{\textsc{Refit}-Chips} and \mbox{\textsc{Refit}-Links} improve the serving cost-efficiency by 23\% and 33\%, whereas \sys improves it by 70\% with both investment paths, as the added A100 GPUs run prefill for a decode instance on another accelerator machine \mbox{over the upgraded RDMA interconnect links.}

\vspace{0.25em}

\begin{table}[t]
\caption{\textcolor{black}{Reconfigured} clusters and model deployments of \mbox{\textcolor{black}{Opt-Deploy}}, \mbox{\textsc{Refit}-Chips}, \mbox{\textsc{Refit}-Links}, and \sys for 70B on GitHub Copilot Coding Agent on Cluster 2. The notation and the Send/recv column follow Table~\ref{tab:budgetdeploy}.}
\label{tab:ablationdeploy}
\centering
\footnotesize
\newcommand{\ablationtable}{\begin{tabular}{l|c|c|l|c|c|l}
\hline
 & \multicolumn{3}{c|}{\textbf{\mbox{\textcolor{black}{Opt-Deploy}}}} & \multicolumn{3}{c}{\textbf{\textsc{Refit}-Chips}} \\ \cline{2-7}
\textbf{Machine} & \textbf{Chips} & \textbf{Inst.} & \textbf{Send/recv} & \textbf{Chips} & \textbf{Inst.} & \textbf{Send/recv} \\ \hline
A100 & 8 & 1P1D & intra-machine & \multicolumn{3}{c}{removed} \\ \hline
MI250 & 8 & 1P2D & intra-machine & \multicolumn{3}{c}{removed} \\ \hline
H200 & 8 & 1P2D & intra-machine & 6 & 1P1D & intra-machine \\ \hline
MI300X & 8 & 4P1D & intra-machine & 15 & 7P2D & intra-machine \\ \hline
 & \multicolumn{3}{c|}{\textbf{\textsc{Refit}-Links}} & \multicolumn{3}{c}{\textbf{\textsc{Refit}}} \\ \cline{2-7}
\textbf{Machine} & \textbf{Chips} & \textbf{Inst.} & \textbf{Send/recv} & \textbf{Chips} & \textbf{Inst.} & \textbf{Send/recv} \\ \hline
A100 & 8 & 2D & RDMA recv & 12 & 3P & RDMA send \\ \hline
MI250 & 8 & 1P1D & RDMA send & \multicolumn{3}{c}{removed} \\ \hline
H200 & 8 & 1P2D & intra-machine & 6 & 1P1D & intra-machine \\ \hline
MI300X & 8 & 4P1D & intra-machine & 14 & 3D & RDMA recv \\ \hline
\end{tabular}}
\setlength{\tabcolsep}{0pt}\setbox0\hbox{\ablationtable}%
\setlength{\tabcolsep}{\dimexpr(\linewidth-\wd0)/14\relax}%
\ablationtable
\end{table}
\noindent\textbf{Impact of the interconnect links.}
The improvement of \mbox{\textsc{Refit}-Links} varies from 0\% to 33\% in five cases: (\textbf{\underline{i}}) for both models on WritingPrompts on both existing clusters, it is 0\%, as the short input of WritingPrompts favors colocated instances, so that no KV cache crosses the interconnect links; (\textbf{\underline{ii}}) for 122B on GitHub Copilot Coding Agent on Cluster 1, it is 0\%, as Qwen3.5 has a much smaller KV cache than Llama-3.3 (0.3\,GB against 2.2\,GB per request) and the long requests and latency requirements of GitHub Copilot Coding Agent keep the request rate low, so that the TCP interconnect links suffice for the KV-cache transfer; (\textbf{\underline{iii}}) for 122B on OpenSWE on Cluster 1, it is 33\% rather than the 0\% on GitHub Copilot Coding Agent, as the shorter requests of OpenSWE lead to a higher request rate, so that the KV-cache transfer over TCP becomes the performance bottleneck; (\textbf{\underline{iv}}) for 70B on GitHub Copilot Coding Agent on Cluster 2, it is 5\% rather than the 30\% on Cluster 1, as the optimal model deployment runs PD on the H200 GPUs and the MI300X GPUs within their accelerator machines, so that little KV cache crosses the interconnect links; and (\textbf{\underline{v}}) for 122B on OpenSWE on Cluster 2, it is 3\% rather than the 33\% on Cluster 1 for a similar reason, as the optimal model deployment runs colocated instances on the H200 GPUs, so that these transfer no KV cache.
\sys handles all five cases, as it upgrades the interconnect links only where the upgrade truly improves the serving cost-efficiency of the cluster.
Table~\ref{tab:ablationdeploy} shows the \textcolor{black}{reconfigured} clusters and the model deployments of \mbox{\textcolor{black}{Opt-Deploy}}, \mbox{\textsc{Refit}-Chips}, \mbox{\textsc{Refit}-Links}, and \sys for 70B on \mbox{GitHub Copilot Coding Agent on Cluster 2.}

\subsection{Search Performance and Accuracy (RQ3)}
\label{sec:rq3}
\begin{figure}[t]
\centering
\includegraphics[width=\columnwidth]{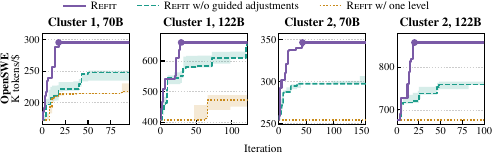}
\caption{Highest serving cost-efficiency found after every iteration by \sys, \textsc{Refit} w/o guided adjustments, and \textsc{Refit} w/ one level for 70B and 122B on OpenSWE on Cluster 1 and Cluster 2. The dot marks the iteration at which \sys converges, and the band of a variant is the interquartile range of the serving cost-efficiency across its random seeds.}
\label{fig:rq3search}
\end{figure}
\begin{figure}[t]
\centering
\includegraphics[width=\columnwidth]{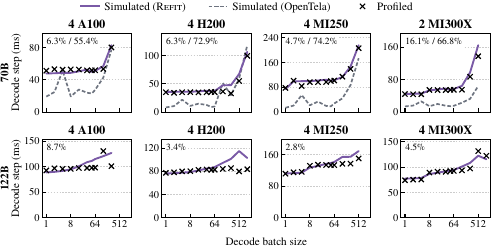}
\caption{Example of the simulated and the profiled decode step time by batch size for eight instances of 70B and 122B on the four types of accelerator chips of Cluster 2. The title of a panel states the accelerator chips of the instance, and the number in a panel is the median error of the simulator over all profiled decode step times of the instance. For 70B, the dashed line and the second number in a panel are the roofline model of OpenTela~\cite{yao2026opentela} and its median error, respectively.}
\label{fig:rq3step}
\end{figure}
\noindent\textbf{Search efficiency and effectiveness.}
We compare the scheduling algorithm of \sys (\S\ref{sec:sched}) with two variants on OpenSWE: (\textbf{\underline{i}}) \mbox{\textbf{\textsc{Refit} w/o guided adjustments}} applies random node adjustments to random nodes in the upper level (\S\ref{sec:upper}) and keeps the lower level; and (\textbf{\underline{ii}}) \mbox{\textbf{\textsc{Refit} w/ one level}} searches the \textcolor{black}{reconfigured} cluster and the model deployment jointly at one level.
One iteration is one repetition of the tree search of \sys, with the same number of replays for \textsc{Refit} w/o guided adjustments and the same number of candidates for \textsc{Refit} w/ one level.
\mbox{Figure~\ref{fig:rq3search}} shows the highest serving cost-efficiency that each of them finds after every iteration.
\sys converges after 18 to 43 iterations, which take 4,918 to 19,543 replays.
In comparison, \textsc{Refit} w/o guided adjustments needs 2.3$\times$ to 4.1$\times$ as many iterations (13,476 to 43,903 replays) and reaches 46\% to 96\% of the improvement of \mbox{\sys} over the existing cluster, as its node adjustments do not follow the utilization of the accelerator chips and interconnect links, and \textsc{Refit} w/ one level needs 2.3$\times$ to 4.8$\times$ as many iterations on Cluster 1 and reaches 26\% to 36\% of this improvement, as it has to find a \textcolor{black}{reconfigured} cluster and its model deployment at the same time.
Both variants perform worse on Cluster 2, as its four types of accelerator chips enlarge the search space, so that \textsc{Refit} w/o guided adjustments reaches 46\% to 47\% of the improvement of \mbox{\sys} and \textsc{Refit} w/ one level finds no \textcolor{black}{reconfigured} cluster that improves over the existing cluster.

\vspace{0.25em}

\noindent\textbf{Simulator accuracy.}
We compare the decode step time of the simulator of \sys (\S\ref{sec:sim}) with the profiled decode step time on the accelerator chips of Cluster 2.
\mbox{Figure~\ref{fig:rq3step}} shows an example for eight instances of different models and accelerator chips.
The simulated decode step time follows the profiled one across batch sizes, with a median error of 2.8\% to 16.1\% for the eight instances.
For example, for 70B on four H200 GPUs, the profiled decode step time stays at about 35\,ms up to a batch size of 64 and rises to 100\,ms at a batch size of 1,024, and the simulated decode step time rises from 36\,ms to 107\,ms accordingly.
We further validate the simulator on 847 profiled configurations, each of which runs one prefill, decode, or colocated instance of 70B or 122B on OpenSWE or WritingPrompts at a given request rate.
On these configurations, the median error of the simulator is 5.1\% for the serving throughput, 4.4\% for the TPOT, and 8.0\% for the TTFT.
In comparison, the roofline model of OpenTela~\cite{yao2026opentela} has a median error of 55.4\% to 74.2\% for the four 70B instances.
\section{Discussion}
\label{sec:discussion}
\noindent\textbf{\textcolor{black}{Target scenario.}}
\sys \textcolor{black}{reconfigures} a cluster for one target model and its workload, as existing production platforms keep a separate pool of accelerator machines for each model and workload class~\cite{jaiswal2025sageserve,xiang2025aegaeon,anthropic2025postmortem,openai2026codexspark}.
For example, Microsoft Office 365 maintains separate pools for its interactive and non-interactive workloads and for each model in each of its regions~\cite{jaiswal2025sageserve}, and Alibaba Cloud Model Studio reserves dedicated GPUs for each of its models~\cite{xiang2025aegaeon}.
Anthropic routes its short-context and long-context requests to two separate server pools~\cite{anthropic2025postmortem}, and OpenAI serves its real-time coding model on a separate latency-first tier of Cerebras accelerator chips~\cite{openai2026codexspark}.
The existing cluster of \sys is one such pool.

\vspace{0.25em}

\noindent\textbf{Model and workload changes.}
\sys handles model and workload changes at two time scales.
For short-term workload changes (e.g., the request rate follows a diurnal pattern~\cite{jaiswal2025sageserve,stojkovic2025dynamollm,xiang2026servegen}), analogous to existing work~\cite{nvidia2026dynamoplanner,stojkovic2025dynamollm}, \mbox{\sys} adjusts only the accelerator chips: it reruns the scheduling algorithm (\S\ref{sec:sched}) with only the first investment path in the tree search, which scales the current \textcolor{black}{reconfigured} cluster to its best sub-cluster or extension and optimizes its model deployment accordingly.
For long-term model and workload changes (e.g., a new model is released or a new workload type emerges~\cite{jaiswal2025sageserve}), \mbox{\sys} adjusts both the accelerator chips and the interconnect links: it reruns the scheduling algorithm with both investment paths in the tree search, which \textcolor{black}{reconfigures} the current \textcolor{black}{reconfigured} cluster and optimizes its model deployment accordingly~\cite{poutievski2022jupiter,stojkovic2026lifecycle}.\looseness=-1

\section{Conclusion}
This paper presents \sys, a cluster reconfiguration framework for cost-efficient LLM serving on cross-vendor clusters.
Our characterization of the two investment paths shows that neither investment path dominates across the models and workloads we evaluate, and that the benefit of each investment depends on the target model and workload, the model deployment, the other investment, and the investment budget.
\sys therefore jointly adjusts the accelerator chips and the interconnect links of an existing cluster for the target model and workload.
\sys prices both investment paths in one currency with a cost model, estimates the serving throughput and latency of each candidate reconfiguration with a simulator, and selects the reconfigured cluster and its model deployment with a two-level scheduling algorithm.
Across two models and three workloads on two existing cross-vendor clusters, \sys improves the serving cost-efficiency by 45\% on average (up to 70\%) over the optimized model deployment on the existing cluster, by 12\% on average (up to 38\%) over adjusting accelerator chips alone, and by 34\% on average (up to 64\%) over adjusting interconnect links alone.
These results show that a cross-vendor cluster should be reconfigured for the model and workload that it serves, which also informs the configuration of future cross-vendor clusters.

\section*{Acknowledgments}
Sky Computing Lab is supported by gifts from Accenture, Algorithmic SuperIntelligence Labs, Amazon, AMD, Anyscale, Broadcom, cmpnd, Google, IBM, Intel, Intesa Sanpaolo, Lambda, Lightspeed, Mirendil, NVIDIA, Soma Labs, and VESSL.

\bibliographystyle{plain}
\bibliography{references}

\begin{thebibliography}{10}

\bibitem{agrawal2024sarathi}
A.~Agrawal, N.~Kedia, A.~Panwar, J.~Mohan, N.~Kwatra, B.~Gulavani, A.~Tumanov,
  and R.~Ramjee.
\newblock Taming throughput-latency tradeoff in {LLM} inference with
  {Sarathi-Serve}.
\newblock In {\em 18th USENIX Symposium on Operating Systems Design and
  Implementation (OSDI 24)}, pages 117--134, 2024.

\bibitem{ahmad2026openswetraces}
W.~U. Ahmad, N.~Ludwig, S.~Majumdar, and B.~Ginsburg.
\newblock {Open-SWE-Traces}: Advancing dual-mode multilingual distillation for
  software engineering agents.
\newblock In {\em Findings of the Association for Computational Linguistics:
  EMNLP 2026}, pages 2668--2679, 2026.
\newblock Dataset:
  \url{https://huggingface.co/datasets/nvidia/Open-SWE-Traces}.

\bibitem{akash2026a100}
{Akash Network}.
\newblock {NVIDIA A100} {GPU} guide 2026: Specs, benchmarks \& pricing.
\newblock
  \url{https://akash.network/the-bid/nvidia-a100-gpu-guide-2026-specs-benchmarks-pricing/},
  2026.
\newblock August 16, 2026; accessed 2026-11-11.

\bibitem{amd2026mi250page}
{AMD}.
\newblock {AMD Instinct MI250} accelerators.
\newblock
  \url{https://www.amd.com/en/products/accelerators/instinct/mi200/mi250.html}.
\newblock Accessed 2026-11-11.

\bibitem{amd2026mi300xpage}
{AMD}.
\newblock {AMD Instinct MI300X} accelerators.
\newblock
  \url{https://www.amd.com/en/products/accelerators/instinct/mi300/mi300x.html}.
\newblock Accessed 2026-12-02.

\bibitem{amd2025rccl}
{AMD}.
\newblock {RCCL}: {ROCm} communication collectives library.
\newblock \url{https://github.com/ROCm/rccl}.
\newblock Accessed 2026-11-07.

\bibitem{amd2021mi200}
{AMD}.
\newblock New {AMD Instinct MI200} series accelerators bring leadership {HPC}
  and {AI} performance to power exascale systems and more.
\newblock
  \url{https://www.amd.com/en/newsroom/press-releases/2021-11-8-new-amd-instinct-mi200-series-accelerators-bring-.html},
  2021.
\newblock Press release, November 8, 2021. Accessed 2026-11-08.

\bibitem{amd2024roadmap}
{AMD}.
\newblock {AMD} accelerates pace of data center {AI} innovation and leadership
  with expanded {AMD Instinct GPU} roadmap.
\newblock
  \url{https://www.amd.com/en/newsroom/press-releases/2024-6-2-amd-accelerates-pace-of-data-center-ai-innovation-.html},
  2024.
\newblock Press release, June 2, 2024. Accessed 2026-11-08.

\bibitem{amd2025mi350}
{AMD}.
\newblock {AMD} unveils vision for an open {AI} ecosystem, detailing new
  silicon, software and systems at {Advancing AI 2025}.
\newblock
  \url{https://ir.amd.com/news-events/press-releases/detail/1255/amd-unveils-vision-for-an-open-ai-ecosystem-detailing-new-silicon-software-and-systems-at-advancing-ai-2025},
  2025.
\newblock Press release, June 12, 2025. Accessed 2026-11-08.

\bibitem{amd2026mi400}
{AMD}.
\newblock {AAI 2026}: {AMD} launches {AMD Instinct MI400} series {GPUs} for
  frontier {AI}, {HPC}.
\newblock \url{https://newsroom.amd.com/news/aai-2026-mi400-instinct-update/},
  2026.
\newblock Press release, July 23, 2026. Accessed 2026-11-08.

\bibitem{aminabadi2022deepspeed}
R.~Y. Aminabadi, S.~Rajbhandari, A.~A. Awan, C.~Li, D.~Li, E.~Zheng, O.~Ruwase,
  S.~Smith, M.~Zhang, J.~Rasley, and Y.~He.
\newblock {DeepSpeed-Inference}: Enabling efficient inference of transformer
  models at unprecedented scale.
\newblock In {\em SC22: International Conference for High Performance
  Computing, Networking, Storage and Analysis}, pages 1--15, 2022.

\bibitem{anthropic2025tpu}
{Anthropic}.
\newblock Expanding our use of {Google Cloud} {TPUs} and services.
\newblock
  \url{https://www.anthropic.com/news/expanding-our-use-of-google-cloud-tpus-and-services},
  2025.
\newblock October 23, 2025; accessed 2026-11-06.

\bibitem{anthropic2025postmortem}
{Anthropic}.
\newblock A postmortem of three recent issues.
\newblock
  \url{https://www.anthropic.com/engineering/a-postmortem-of-three-recent-issues},
  2025.
\newblock September 17, 2025; accessed 2026-11-26.

\bibitem{aubakirova2026stateofai}
M.~Aubakirova, A.~Atallah, C.~Clark, J.~Summerville, and A.~Midha.
\newblock State of {AI}: An empirical 100 trillion token study with
  {OpenRouter}.
\newblock arXiv preprint arXiv:2601.10088, 2026.

\bibitem{barroso2018datacenter}
L.~A. Barroso, U.~H{\"o}lzle, and P.~Ranganathan.
\newblock {\em The Datacenter as a Computer: Designing Warehouse-Scale
  Machines}.
\newblock Synthesis Lectures on Computer Architecture. Morgan \& Claypool,
  third edition, 2018.

\bibitem{benson2010network}
T.~Benson, A.~Akella, and D.~A. Maltz.
\newblock Network traffic characteristics of data centers in the wild.
\newblock In {\em Proceedings of the 10th ACM SIGCOMM Conference on Internet
  Measurement (IMC)}, 2010.

\bibitem{cao2024moelightning}
S.~Cao, S.~Liu, T.~Griggs, P.~Schafhalter, X.~Liu, Y.~Sheng, J.~E. Gonzalez,
  M.~Zaharia, and I.~Stoica.
\newblock {MoE-Lightning}: High-throughput {MoE} inference on
  memory-constrained {GPUs}.
\newblock In {\em Proceedings of the 30th ACM International Conference on
  Architectural Support for Programming Languages and Operating Systems, Volume
  1 (ASPLOS 25)}, pages 715--730, 2025.

\bibitem{chen2025multivendor}
X.~Chen, R.~Shi, L.~Zhao, L.~Wang, X.~Jin, Y.~Chen, and H.~Sun.
\newblock Disaggregated prefill and decoding inference system for large
  language model serving on multi-vendor {GPUs}.
\newblock arXiv preprint arXiv:2509.17542, 2025.

\bibitem{choi2026topologies}
J.~Choi, S.~Son, S.~Choi, H.~Kim, Y.~S. Shao, S.~Shenker, S.~Ratnasamy, and
  B.~Nikolic.
\newblock Rethinking network topologies for cost-effective mixture-of-experts
  {LLM} serving.
\newblock arXiv preprint arXiv:2605.00254, 2026.

\bibitem{choquette2023h100}
J.~Choquette.
\newblock {NVIDIA} {Hopper} {H100} {GPU}: Scaling performance.
\newblock {\em IEEE Micro}, 43(3):9--17, 2023.

\bibitem{chowdhery2023palm}
A.~Chowdhery, S.~Narang, J.~Devlin, M.~Bosma, G.~Mishra, A.~Roberts, P.~Barham,
  H.~W. Chung, C.~Sutton, S.~Gehrmann, et~al.
\newblock {PaLM}: Scaling language modeling with pathways.
\newblock {\em Journal of Machine Learning Research}, 24(240):1--113, 2023.

\bibitem{cisco2026mlperf}
{Cisco}.
\newblock Industry's first {MLPerf} inference benchmarking across multi-vendor
  accelerators.
\newblock Cisco Blogs,
  \url{https://blogs.cisco.com/datacenter/industrys-first-mlperf-inference-benchmarking-across-multi-vendor-accelerators/},
  2026.
\newblock Accessed 2026-11-06.

\bibitem{deepseek2024v3}
{DeepSeek-AI}.
\newblock {DeepSeek-V3} technical report.
\newblock arXiv preprint arXiv:2412.19437, 2024.

\bibitem{fan2018hierarchical}
A.~Fan, M.~Lewis, and Y.~Dauphin.
\newblock Hierarchical neural story generation.
\newblock In {\em Proceedings of the 56th Annual Meeting of the Association for
  Computational Linguistics (Volume 1: Long Papers)}, pages 889--898, 2018.

\bibitem{fireworks2024llama}
{Fireworks AI}.
\newblock Introducing {Llama} 3.1 inference endpoints in partnership with
  {Meta}.
\newblock
  \url{https://fireworks.ai/blog/introducing-llama3-1-405b-on-fireworks}, 2024.
\newblock July 23, 2024; accessed 2026-11-06.

\bibitem{gangidi2024rdma}
A.~Gangidi, R.~Miao, S.~Zheng, S.~J. Bondu, G.~Goes, H.~Morsy, R.~Puri,
  M.~Riftadi, A.~J. Shetty, J.~Yang, S.~Zhang, M.~Jimenez~Fernandez,
  S.~Gandham, and H.~Zeng.
\newblock {RDMA} over {Ethernet} for distributed {AI} training at {Meta} scale.
\newblock In {\em Proceedings of the ACM SIGCOMM 2024 Conference (SIGCOMM)},
  2024.

\bibitem{google2025ironwood}
{Google}.
\newblock {Ironwood}: The first {Google TPU} for the age of inference.
\newblock
  \url{https://blog.google/products/google-cloud/ironwood-tpu-age-of-inference/},
  2025.
\newblock Blog post, April 9, 2025. Accessed 2026-11-08.

\bibitem{google2024trillium}
{Google Cloud}.
\newblock Introducing {Trillium}, sixth-generation {TPUs}.
\newblock
  \url{https://cloud.google.com/blog/products/compute/introducing-trillium-6th-gen-tpus},
  2024.
\newblock Blog post, May 14, 2024. Accessed 2026-11-08.

\bibitem{google2026gpus}
{Google Cloud}.
\newblock {GPU} machine types.
\newblock \url{https://docs.cloud.google.com/compute/docs/gpus}, 2026.
\newblock Compute Engine documentation. Accessed 2026-11-08.

\bibitem{google2026tpuv4}
{Google Cloud}.
\newblock {TPU} v4.
\newblock \url{https://docs.cloud.google.com/tpu/docs/v4}, 2026.
\newblock Cloud TPU documentation. Accessed 2026-11-08.

\bibitem{grattafiori2024llama3}
A.~Grattafiori, A.~Dubey, A.~Jauhri, et~al.
\newblock The {Llama} 3 herd of models.
\newblock arXiv preprint arXiv:2407.21783, 2024.

\bibitem{griggs2024melange}
T.~Griggs, X.~Liu, J.~Yu, D.~Kim, W.-L. Chiang, A.~Cheung, and I.~Stoica.
\newblock M{\'e}lange: Cost efficient large language model serving by
  exploiting {GPU} heterogeneity.
\newblock arXiv preprint arXiv:2404.14527, 2024.

\bibitem{guo2016rdma}
C.~Guo, H.~Wu, Z.~Deng, G.~Soni, J.~Ye, J.~Padhye, and M.~Lipshteyn.
\newblock {RDMA} over commodity {Ethernet} at scale.
\newblock In {\em Proceedings of the 2016 ACM SIGCOMM Conference (SIGCOMM)},
  2016.

\bibitem{intel2026e810ordering}
{Intel}.
\newblock {Intel} {Ethernet} network adapter {E810-XXVDA2} ordering \&
  compliance.
\newblock
  \url{https://www.intel.com/content/www/us/en/products/sku/189760/intel-ethernet-network-adapter-e810xxvda2/ordering.html}.
\newblock Accessed 2026-11-19.

\bibitem{intel2026e810brief}
{Intel}.
\newblock {Intel} {Ethernet} network adapter {E810-XXVDA2} product brief.
\newblock
  \url{https://cdrdv2-public.intel.com/641674/Intel\%20Ethernet\%20Network\%20Adapter\%20E810-XXVDA2\%20Product\%20Brief.pdf}.
\newblock Accessed 2026-11-11.

\bibitem{jaiswal2025sageserve}
S.~Jaiswal, K.~Jain, Y.~Simmhan, A.~Parayil, A.~Mallick, R.~Wang, R.~{St.
  Amant}, C.~Bansal, V.~R{\"u}hle, A.~Kulkarni, S.~Kofsky, and S.~Rajmohan.
\newblock {SageServe}: Optimizing {LLM} serving on cloud data centers with
  forecast aware auto-scaling.
\newblock {\em Proceedings of the ACM on Measurement and Analysis of Computing
  Systems}, 9(3):1--24, 2025.

\bibitem{jia2019taso}
Z.~Jia, O.~Padon, J.~Thomas, T.~Warszawski, M.~Zaharia, and A.~Aiken.
\newblock {TASO}: Optimizing deep learning computation with automatic
  generation of graph substitutions.
\newblock In {\em Proceedings of the 27th ACM Symposium on Operating Systems
  Principles (SOSP)}, 2019.

\bibitem{jia2019metaflow}
Z.~Jia, J.~Thomas, T.~Warszawski, M.~Gao, M.~Zaharia, and A.~Aiken.
\newblock Optimizing {DNN} computation with relaxed graph substitutions.
\newblock In {\em Proceedings of the 2nd Conference on Systems and Machine
  Learning (SysML)}, 2019.

\bibitem{jiang2025demystifying}
Y.~Jiang, F.~Fu, X.~Yao, G.~He, X.~Miao, A.~Klimovic, B.~Cui, B.~Yuan, and
  E.~Yoneki.
\newblock Demystifying cost-efficiency in {LLM} serving over heterogeneous
  {GPUs}.
\newblock In {\em International Conference on Machine Learning (ICML)}, 2025.

\bibitem{jiang2026cluster}
Y.~Jiang, P.~Glu{\v{s}}ac, B.~Yuan, and E.~Yoneki.
\newblock Introducing cluster efficiency to {LLM} serving: Pooling economical
  accelerators over fast interconnects.
\newblock arXiv preprint arXiv:2611.02975, 2026.

\bibitem{jiang2023hexgen}
Y.~Jiang, R.~Yan, X.~Yao, Y.~Zhou, B.~Chen, and B.~Yuan.
\newblock {HexGen}: Generative inference of large language model over
  heterogeneous environment.
\newblock In {\em International Conference on Machine Learning (ICML)}, 2024.

\bibitem{jouppi2023tpuv4}
N.~Jouppi, G.~Kurian, S.~Li, P.~Ma, R.~Nagarajan, L.~Nai, N.~Patil,
  S.~Subramanian, A.~Swing, B.~Towles, C.~Young, X.~Zhou, Z.~Zhou, and D.~A.
  Patterson.
\newblock {TPU} v4: An optically reconfigurable supercomputer for machine
  learning with hardware support for embeddings.
\newblock In {\em Proceedings of the 50th Annual International Symposium on
  Computer Architecture (ISCA '23)}, pages 1--14, 2023.

\bibitem{jouppi2021tpuv4i}
N.~P. Jouppi, D.~H. Yoon, M.~Ashcraft, M.~Gottscho, T.~B. Jablin, G.~Kurian,
  J.~Laudon, S.~Li, P.~Ma, X.~Ma, T.~Norrie, N.~Patil, S.~Prasad, C.~Young,
  Z.~Zhou, and D.~Patterson.
\newblock Ten lessons from three generations shaped {Google}'s {TPUv4i}:
  Industrial product.
\newblock In {\em Proceedings of the 48th Annual International Symposium on
  Computer Architecture (ISCA '21)}, pages 1--14, 2021.

\bibitem{kwon2023vllm}
W.~Kwon, Z.~Li, S.~Zhuang, Y.~Sheng, L.~Zheng, C.~H. Yu, J.~E. Gonzalez,
  H.~Zhang, and I.~Stoica.
\newblock Efficient memory management for large language model serving with
  {PagedAttention}.
\newblock In {\em Proceedings of the 29th Symposium on Operating Systems
  Principles (SOSP)}, pages 611--626, 2023.

\bibitem{lepikhin2021gshard}
D.~Lepikhin, H.~Lee, Y.~Xu, D.~Chen, O.~Firat, Y.~Huang, M.~Krikun, N.~Shazeer,
  and Z.~Chen.
\newblock {GShard}: Scaling giant models with conditional computation and
  automatic sharding.
\newblock In {\em International Conference on Learning Representations (ICLR)},
  2021.

\bibitem{leswing2024blackwellprice}
K.~Leswing.
\newblock Nvidia's latest {AI} chip will cost more than \$30,000, {CEO} says.
\newblock CNBC,
  \url{https://www.nbcsandiego.com/news/business/money-report/nvidias-latest-ai-chip-will-cost-more-than-30000-ceo-says/3465447/},
  2024.
\newblock March 19, 2024; accessed 2026-11-11.

\bibitem{liu2026copilottraces}
B.~Liu, H.~Qiu, {\'I}.~Goiri, R.~Fonseca, R.~Bianchini, and E.~Choukse.
\newblock Agentic coding in the wild: Characterizing {GitHub Copilot} traces at
  production scale.
\newblock arXiv preprint arXiv:2608.00101, 2026.

\bibitem{liu2018progressive}
C.~Liu, B.~Zoph, M.~Neumann, J.~Shlens, W.~Hua, L.-J. Li, L.~Fei-Fei,
  A.~Yuille, J.~Huang, and K.~Murphy.
\newblock Progressive neural architecture search.
\newblock In {\em Proceedings of the European Conference on Computer Vision
  (ECCV)}, 2018.

\bibitem{liu2024cachegen}
Y.~Liu, H.~Li, Y.~Cheng, S.~Ray, Y.~Huang, Q.~Zhang, K.~Du, J.~Yao, S.~Lu,
  G.~Ananthanarayanan, M.~Maire, H.~Hoffmann, A.~Holtzman, and J.~Jiang.
\newblock {CacheGen}: {KV} cache compression and streaming for fast large
  language model serving.
\newblock In {\em Proceedings of the ACM SIGCOMM 2024 Conference}, 2024.

\bibitem{mei2025helix}
Y.~Mei, Y.~Zhuang, X.~Miao, J.~Yang, Z.~Jia, and R.~Vinayak.
\newblock {Helix}: Serving large language models over heterogeneous {GPUs} and
  network via max-flow.
\newblock In {\em Proceedings of the 30th ACM International Conference on
  Architectural Support for Programming Languages and Operating Systems
  (ASPLOS)}, pages 586--602, 2025.

\bibitem{meta2026muse}
{Meta}.
\newblock Introducing {Muse}: The world's first personal {AI} agent built for
  everyone.
\newblock
  \url{https://about.fb.com/news/2026/09/introducing-muse-personal-ai-agent/},
  2026.
\newblock September 8, 2026; accessed 2026-11-06.

\bibitem{meta2026amd}
{Meta}.
\newblock {Meta} and {AMD} partner for long-term {AI} infrastructure agreement.
\newblock
  \url{https://about.fb.com/news/2026/02/meta-amd-partner-longterm-ai-infrastructure-agreement/},
  2026.
\newblock February 24, 2026; accessed 2026-12-08.

\bibitem{meta2026musespark}
{Meta AI}.
\newblock Introducing {Muse Spark Open}, the most capable {US} open-weight
  model to date.
\newblock \url{https://research.meta.ai/blog/muse-spark-open}, 2026.
\newblock October 15, 2026; accessed 2026-11-06.

\bibitem{moreh2026crossvendor}
{Moreh}.
\newblock Cross-vendor disaggregated inference: {GPT-OSS} 120b across {NVIDIA}
  {H100} and {AMD} {MI300X}.
\newblock Technical report,
  \url{https://moreh.io/technical-report/cross-vendor-disaggregated-inference-gpt-oss-120b-across-nvidia-h100-and-amd-mi300x-260318/},
  2026.
\newblock March 18, 2026; accessed 2026-11-06.

\bibitem{naddod2026splitter}
{NADDOD}.
\newblock 1 m twin-port 800{Gb/s} {OSFP} to 2x400{Gb/s} {OSFP} passive copper
  splitter cable ({O2O112-800G-CU1}).
\newblock \url{https://www.naddod.com/products/102278.html}.
\newblock Accessed 2026-11-16.

\bibitem{naddod2026sn5600}
{NADDOD}.
\newblock {NVIDIA/Mellanox SN5600} ({920-9N42F-00RI-7C0}) {Spectrum-4} 800{GbE}
  {OSFP} {2U} {Ethernet} switch.
\newblock \url{https://www.naddod.com/products/nvidia-networking/102424}.
\newblock Accessed 2026-11-16.

\bibitem{narayanan2021megatron}
D.~Narayanan, M.~Shoeybi, J.~Casper, P.~LeGresley, M.~Patwary, V.~Korthikanti,
  D.~Vainbrand, P.~Kashinkunti, J.~Bernauer, B.~Catanzaro, A.~Phanishayee, and
  M.~Zaharia.
\newblock Efficient large-scale language model training on {GPU} clusters using
  {Megatron-LM}.
\newblock In {\em Proceedings of the International Conference for High
  Performance Computing, Networking, Storage and Analysis (SC '21)}, pages
  1--15, 2021.

\bibitem{nvidia2026connectx7spec}
{NVIDIA}.
\newblock {ConnectX-7} adapter cards user manual: Specifications.
\newblock \url{https://networking-docs.nvidia.com/connectx7hw/Specifications}.
\newblock Accessed 2026-11-11.

\bibitem{nvidia2025nccl}
{NVIDIA}.
\newblock {NCCL}: Optimized primitives for collective multi-{GPU}
  communication.
\newblock \url{https://github.com/NVIDIA/nccl}.
\newblock Accessed 2026-11-07.

\bibitem{nvidia2025nixl}
{NVIDIA}.
\newblock {NIXL}: {NVIDIA} inference transfer library.
\newblock \url{https://github.com/ai-dynamo/nixl}.
\newblock Accessed 2026-11-07.

\bibitem{nvidia2026a100page}
{NVIDIA}.
\newblock {NVIDIA A100} tensor core {GPU}.
\newblock \url{https://www.nvidia.com/en-us/data-center/a100/}.
\newblock Accessed 2026-11-11.

\bibitem{nvidia2026dynamoplanner}
{NVIDIA}.
\newblock {NVIDIA Dynamo} planner.
\newblock
  \url{https://docs.nvidia.com/dynamo/v1.6.2/knowledge-base/modular-components/planner/overview}.
\newblock Accessed 2026-11-27.

\bibitem{nvidia2026h100page}
{NVIDIA}.
\newblock {NVIDIA H100} tensor core {GPU}.
\newblock \url{https://www.nvidia.com/en-us/data-center/h100/}.
\newblock Accessed 2026-11-11.

\bibitem{nvidia2026h200page}
{NVIDIA}.
\newblock {NVIDIA H200} {GPU}.
\newblock \url{https://www.nvidia.com/en-us/data-center/h200/}.
\newblock Accessed 2026-11-30.

\bibitem{nvidia2026sn5600spec}
{NVIDIA}.
\newblock {NVIDIA Spectrum-4} {SN5000} {2U} switch systems hardware user
  manual: Specifications.
\newblock \url{https://networking-docs.nvidia.com/sn5000hw/specifications}.
\newblock Accessed 2026-11-16.

\bibitem{nvidia2017volta}
{NVIDIA}.
\newblock {NVIDIA} launches revolutionary {Volta GPU} platform, fueling next
  era of {AI} and high performance computing.
\newblock
  \url{https://nvidianews.nvidia.com/news/nvidia-launches-revolutionary-volta-gpu-platform-fueling-next-era-of-ai-and-high-performance-computing},
  2017.
\newblock Press release, May 10, 2017. Accessed 2026-11-08.

\bibitem{nvidia2024blackwell}
{NVIDIA}.
\newblock {NVIDIA Blackwell} platform arrives to power a new era of computing.
\newblock
  \url{https://nvidianews.nvidia.com/news/nvidia-blackwell-platform-arrives-to-power-a-new-era-of-computing},
  2024.
\newblock Press release, March 18, 2024. Accessed 2026-11-08.

\bibitem{nvidia2025blackwellultra}
{NVIDIA}.
\newblock {NVIDIA Blackwell Ultra AI} factory platform paves way for age of
  {AI} reasoning.
\newblock
  \url{https://nvidianews.nvidia.com/news/nvidia-blackwell-ultra-ai-factory-platform-paves-way-for-age-of-ai-reasoning},
  2025.
\newblock Press release, March 18, 2025. Accessed 2026-11-08.

\bibitem{nvidia2026rubin}
{NVIDIA}.
\newblock {NVIDIA Vera Rubin} opens agentic {AI} frontier.
\newblock \url{https://nvidianews.nvidia.com/news/nvidia-vera-rubin-platform},
  2026.
\newblock Press release, March 16, 2026. Accessed 2026-11-08.

\bibitem{openai2026codexspark}
{OpenAI}.
\newblock Introducing {GPT-5.3-Codex-Spark}.
\newblock \url{https://openai.com/index/introducing-gpt-5-3-codex-spark/},
  2026.
\newblock February 12, 2026; accessed 2026-11-26.

\bibitem{park2026hawk}
J.~Park, J.~Yoon, K.~Kim, H.~Lee, S.~Ahn, and K.~Kim.
\newblock {HAWK}: Heterogeneity-aware {KV} cache transfer for efficient
  {GPU-NPU} phase-disaggregated {LLM} inference.
\newblock arXiv preprint arXiv:2610.29873, 2026.

\bibitem{patel2024power}
P.~Patel, E.~Choukse, C.~Zhang, {\'I}.~Goiri, B.~Warrier, N.~Mahalingam, and
  R.~Bianchini.
\newblock Characterizing power management opportunities for {LLMs} in the
  cloud.
\newblock In {\em Proceedings of the 29th ACM International Conference on
  Architectural Support for Programming Languages and Operating Systems, Volume
  3 (ASPLOS)}, 2024.

\bibitem{patel2024splitwise}
P.~Patel, E.~Choukse, C.~Zhang, A.~Shah, {\'I}.~Goiri, S.~Maleki, and
  R.~Bianchini.
\newblock {Splitwise}: Efficient generative {LLM} inference using phase
  splitting.
\newblock In {\em Proceedings of the 51st Annual International Symposium on
  Computer Architecture (ISCA)}, pages 118--132, 2024.

\bibitem{peng2023chipletcloud}
H.~Peng, S.~Davidson, R.~Shi, S.~L. Song, and M.~Taylor.
\newblock Chiplet cloud: Building {AI} supercomputers for serving large
  generative language models.
\newblock arXiv preprint arXiv:2307.02666, 2023.

\bibitem{pope2023efficiently}
R.~Pope, S.~Douglas, A.~Chowdhery, J.~Devlin, J.~Bradbury, J.~Heek, K.~Xiao,
  S.~Agrawal, and J.~Dean.
\newblock Efficiently scaling transformer inference.
\newblock In {\em Proceedings of Machine Learning and Systems}, volume~5, pages
  606--624, 2023.

\bibitem{poutievski2022jupiter}
L.~Poutievski, O.~Mashayekhi, J.~Ong, A.~Singh, M.~Tariq, R.~Wang, J.~Zhang,
  V.~Beauregard, P.~Conner, S.~Gribble, R.~Kapoor, S.~Kratzer, N.~Li, H.~Liu,
  K.~Nagaraj, J.~Ornstein, S.~Sawhney, R.~Urata, L.~Vicisano, K.~Yasumura,
  S.~Zhang, J.~Zhou, and A.~Vahdat.
\newblock {Jupiter} evolving: Transforming {Google}'s datacenter network via
  optical circuit switches and software-defined networking.
\newblock In {\em Proceedings of the ACM SIGCOMM 2022 Conference (SIGCOMM)},
  pages 66--85, 2022.

\bibitem{qin2025mooncake}
R.~Qin, Z.~Li, W.~He, J.~Cui, F.~Ren, M.~Zhang, Y.~Wu, W.~Zheng, and X.~Xu.
\newblock {Mooncake}: Trading more storage for less computation---a
  {KVCache}-centric architecture for serving {LLM} chatbot.
\newblock In {\em 23rd USENIX Conference on File and Storage Technologies (FAST
  25)}, pages 155--170, 2025.

\bibitem{qwen2026qwen35}
{Qwen Team}.
\newblock {Qwen3.5-122B-A10B}.
\newblock \url{https://huggingface.co/Qwen/Qwen3.5-122B-A10B}, 2026.
\newblock Model card. Released February 2026. Accessed 2026-11-08.

\bibitem{qwen2026qwen38}
{Qwen Team}.
\newblock {Qwen3.8-27B}.
\newblock \url{https://huggingface.co/Qwen/Qwen3.8-27B}, 2026.
\newblock Model card. Released August 14, 2026. Accessed 2026-11-08.

\bibitem{russell2021aima}
S.~Russell and P.~Norvig.
\newblock {\em Artificial Intelligence: A Modern Approach}.
\newblock Pearson, 4th edition, 2021.

\bibitem{sabrepc2026mi250}
{SabrePC}.
\newblock {AMD} {100-300000029H} {Instinct MI250} {OAM} graphic card.
\newblock \url{https://www.sabrepc.com/100-300000029H-AMD-S109673347}.
\newblock Accessed 2026-11-11.

\bibitem{shoeybi2019megatron}
M.~Shoeybi, M.~Patwary, R.~Puri, P.~LeGresley, J.~Casper, and B.~Catanzaro.
\newblock {Megatron-LM}: Training multi-billion parameter language models using
  model parallelism.
\newblock arXiv preprint arXiv:1909.08053, 2019.

\bibitem{smith2024mi300}
A.~Smith et~al.
\newblock {AMD Instinct MI300} series modular chiplet package: {HPC} and {AI}
  accelerator for exa-class systems.
\newblock In {\em IEEE International Solid-State Circuits Conference (ISSCC)},
  pages 490--492, 2024.

\bibitem{aiindex2026}
{Stanford Institute for Human-Centered AI}.
\newblock The 2026 {AI} index report.
\newblock \url{https://hai.stanford.edu/ai-index/2026-ai-index-report}, 2026.
\newblock Accessed 2026-12-08.

\bibitem{stojkovic2026lifecycle}
J.~Stojkovic, C.~Zhang, {\'I}.~Goiri, and R.~Bianchini.
\newblock Rearchitecting the datacenter lifecycle for {AI}.
\newblock In {\em Proceedings of the 53rd Annual International Symposium on
  Computer Architecture (ISCA)}, 2026.

\bibitem{stojkovic2025dynamollm}
J.~Stojkovic, C.~Zhang, {\'I}.~Goiri, J.~Torrellas, and E.~Choukse.
\newblock {DynamoLLM}: Designing {LLM} inference clusters for performance and
  energy efficiency.
\newblock In {\em IEEE International Symposium on High-Performance Computer
  Architecture (HPCA)}, 2025.

\bibitem{supermicro2026connectx7}
{Supermicro}.
\newblock {Supermicro} {NVIDIA ConnectX-7} 1-port 400{GbE} {OSFP} adapter card
  ({AOC-CX766003N-SR0}).
\newblock
  \url{https://store.supermicro.com/us_en/supermicro-networking-adapter-card-aoc-cx766003n-sr0.html}.
\newblock Accessed 2026-11-11.

\bibitem{thakur2005collective}
R.~Thakur, R.~Rabenseifner, and W.~Gropp.
\newblock Optimization of collective communication operations in {MPICH}.
\newblock {\em The International Journal of High Performance Computing
  Applications}, 19(1):49--66, 2005.

\bibitem{top500jun2026}
{TOP500}.
\newblock {TOP500} list, {June} 2026.
\newblock \url{https://top500.org/lists/top500/2026/06/}, 2026.
\newblock Accessed 2026-11-08.

\bibitem{wang2026demystifyinghetero}
Z.~Wang, Z.~Wang, F.~Fu, Y.~Lu, J.~Hou, Y.~Chen, X.~Shen, H.~Liu, X.~Li,
  J.~Chen, R.~Gu, D.~Wang, Z.~Tan, Y.~Cheng, H.~Zhang, X.~Huang, P.~Zhang, and
  X.~Hu.
\newblock Demystifying the design space and best practices for heterogeneous
  {LLM} inference and serving.
\newblock arXiv preprint arXiv:2606.29708, 2026.

\bibitem{wei2026hmaserve}
Z.~Wei, Y.~Wang, J.~Yen, M.~Xia, and Z.~Qi.
\newblock {HBM} is not all you need: Efficient disaggregated {LLM} serving
  across memory-heterogeneous accelerators.
\newblock arXiv preprint arXiv:2606.29986, 2026.

\bibitem{williams2009roofline}
S.~Williams, A.~Waterman, and D.~Patterson.
\newblock Roofline: An insightful visual performance model for multicore
  architectures.
\newblock {\em Communications of the ACM}, 52(4):65--76, 2009.

\bibitem{xiang2025aegaeon}
Y.~Xiang, X.~Li, K.~Qian, Y.~Yang, D.~Zhu, W.~Yu, E.~Zhai, X.~Liu, X.~Jin, and
  J.~Zhou.
\newblock {Aegaeon}: Effective {GPU} pooling for concurrent {LLM} serving on
  the market.
\newblock In {\em ACM SIGOPS 31st Symposium on Operating Systems Principles
  (SOSP)}, 2025.

\bibitem{xiang2026servegen}
Y.~Xiang, X.~Li, K.~Qian, Y.~Zhang, W.~Yu, E.~Zhai, X.~Jin, and J.~Zhou.
\newblock {ServeGen}: Workload characterization and generation of large
  language model serving in production.
\newblock In {\em 23rd USENIX Symposium on Networked Systems Design and
  Implementation (NSDI 26)}, 2026.

\bibitem{yao2026opentela}
X.~Yao, Y.~Jiang, I.~Badanin, Q.~Hu, R.~M. Smith, B.~Yuan, I.~Schlag,
  E.~Yoneki, and A.~Klimovic.
\newblock {OpenTela}: Unifying decentralized computing resources for
  heterogeneous {LLM} serving.
\newblock In {\em 20th USENIX Symposium on Operating Systems Design and
  Implementation (OSDI 26)}, pages 1821--1838, 2026.

\bibitem{yu2022orca}
G.-I. Yu, J.~S. Jeong, G.-W. Kim, S.~Kim, and B.-G. Chun.
\newblock {Orca}: A distributed serving system for transformer-based generative
  models.
\newblock In {\em 16th USENIX Symposium on Operating Systems Design and
  Implementation (OSDI 22)}, pages 521--538, 2022.

\bibitem{zhong2024distserve}
Y.~Zhong, S.~Liu, J.~Chen, J.~Hu, Y.~Zhu, X.~Liu, X.~Jin, and H.~Zhang.
\newblock {DistServe}: Disaggregating prefill and decoding for
  goodput-optimized large language model serving.
\newblock In {\em 18th USENIX Symposium on Operating Systems Design and
  Implementation (OSDI 24)}, pages 193--210, 2024.

\bibitem{zhou2025uccl}
Y.~Zhou, Z.~Chen, Z.~Mao, C.~Lao, S.~Yang, P.~G. Kannan, J.~Gao, Y.~Zhao,
  Y.~Wu, K.~You, F.~Ren, Z.~Xu, C.~Raiciu, and I.~Stoica.
\newblock An extensible software transport layer for {GPU} networking.
\newblock arXiv preprint arXiv:2504.17307, 2025.

\bibitem{zhu2026tracelab}
K.~Zhu, M.~Jacob, C.~Ma, Y.~Pan, S.~Wang, A.~Krishnamurthy, and B.~Kasikci.
\newblock {TraceLab}: Characterizing coding agent workloads for {LLM} serving.
\newblock arXiv preprint arXiv:2606.30560, 2026.

\end{thebibliography}
\clearpage
\appendix
\section{Additional Simulator Implementations}
\label{app:sim}
This appendix details the further implementations of the simulator of \sys (\S\ref{sec:impl}) that the main text omits.

\vspace{0.25em}

\noindent\textbf{Prefix caching.}
A request of a multi-turn session shares the prefix of its prompt with its earlier turns, and the serving system keeps the KV cache of this prefix~\cite{kwon2023vllm}. The simulator therefore describes every request by its new tokens and its cached tokens, which the trace of the workload provides. A prefill step processes only the new tokens of a request, whereas its attention also covers the cached tokens. The runtime memory of an instance holds the KV cache of both, and a KV-cache transfer carries only the new tokens when the decode instance already holds the cached prefix.

\vspace{0.25em}

\noindent\textbf{Chunked prefill.}
Chunked prefill limits the tokens that one prefill step processes to a configurable token budget~\cite{agrawal2024sarathi,kwon2023vllm}. The simulator fills this token budget with the prompts of the queued requests in the order of their arrival, and returns a prompt that exceeds the remaining budget to the head of the queue with its remaining tokens. The attention of a later chunk covers the earlier chunks of its prompt. On a colocated instance, every request in decode takes one token of the token budget, and the step produces the next token of these requests together with the chunk of the queued prompt.

\vspace{0.25em}

\noindent\textbf{Early stop of a replay.}
The latency requirement holds at a percentile (\S\ref{sec:setup}), so that a replay tolerates a fixed number of requests that exceed it. The simulator counts these requests during the replay and stops the replay once their number exceeds this tolerance, as the model deployment can no longer meet the latency requirement of the workload.

\vspace{0.25em}

\noindent\textbf{Cached step times.}
The simulator stores the time of every decode step by its batch size and by its mean context length in buckets of 32 tokens, and reuses it for all later decode steps of the instance with the same batch size and bucket.

\end{document}